\documentclass[a4paper,UKenglish,oldauthorstyle,numberwithinsect]{lipics-v2021}
\usepackage{microtype}
\usepackage{needspace}
\usepackage{mathtools}
\usepackage{tikz}
\usetikzlibrary{arrows.meta}
\definecolor{leanPink}{HTML}{D43D79}
\newcommand{\leanIcon}{%
  \tikz[baseline=-.055em,x=1em,y=1em,line width=.055em,
        draw=leanPink,line cap=round,line join=round]{%
    \draw (0,.72) -- (.31,.54) -- (.31,.18) -- (0,0)
          -- (-.31,.18) -- (-.31,.54) -- cycle;
    \draw (-.31,.54) -- (0,.36) -- (.31,.54) (0,.36) -- (0,0);}}
\numberwithin{equation}{section}
\theoremstyle{definition}

\theoremstyle{plain}
\hideLIPIcs
\newcommand{\N}{\mathbb N}
\newcommand{\NN}{\mathbb N_0}
\newcommand{\Z}{\mathbb Z}
\newcommand{\Q}{\mathbb Q}
\newcommand{\F}{\mathbb F}
\newcommand{\one}{\mathbf 1}
\newcommand{\shP}{\mathsf{\#P}}
\newcommand{\FP}{\mathsf{FP}}
\newcommand{\poly}{\operatorname{poly}}
\newcommand{\bits}{\operatorname{bits}}
\newcommand{\rep}[2]{#1^{[#2]}}
\newcommand{\pow}[2]{#1^{\langle #2\rangle}}

\newcommand{\CT}{\operatorname{CT}}
\newcommand{\BT}{Z_{01}}

\newcommand{\Stab}{\operatorname{Stab}}
\newcommand{\SSYT}{\operatorname{SSYT}}
\newcommand{\wt}{\operatorname{wt}}
\newcommand{\shape}{\operatorname{shape}}

\title{A Complexity Dichotomy for Counting Matrices with Prescribed Margins}
\titlerunning{Counting Matrices with Prescribed Margins}
\author{Chenghua Liu}{Institute of Software, Chinese Academy of Sciences, Beijing, China}{liuch.russell@gmail.com}{}{}
\author{Boning Meng}{University of Regensburg, Regensburg, Germany}{mengboning2013@gmail.com}{}{}
\authorrunning{C. Liu and B. Meng}
\Copyright{Chenghua Liu and Boning Meng}
\EventShortTitle{}
\AtBeginDocument{\hypersetup{pdfauthor={Chenghua Liu and Boning Meng},pdfsubject={Counting matrices with prescribed margins}}}
\begin{document}
\nolinenumbers
\maketitle

\begin{abstract}
We introduce a unified model for weighted counting of matrices with
prescribed row and column sums. The local weights are specified by a
fixed rational generating function $F(z)=\sum_{t\ge0}w_tz^t$, with
$w_t\in\Z_{\ge0}$ and $w_0=1$. For unary margins, we prove a complexity
dichotomy: evaluation is polynomial-time computable when $F=1$ and
$\shP$-complete otherwise, under polynomial-time nonadaptive Turing
reductions. Hardness holds even for positive margins with all column
sums equal.
As consequences, we prove $\shP$-completeness for three basic problems:
counting binary matrices with prescribed margins, nonnegative integer
contingency tables with unary margins, and labelled simple graphs with
prescribed degrees.
The proof combines a margin replication identity with an effective
nonvanishing criterion. We also give applications to unary Kostka and
Littlewood--Richardson coefficients and extend the framework to other
local rules and higher-dimensional arrays.
\end{abstract}

\section{Introduction}\label{sec:intro}
How many combinatorial objects satisfy a given collection of constraints?
This question links enumerative combinatorics with the complexity of
exact computation. Approximate counting and random sampling seek other
forms of access to the same sets: an estimate of their size, or a
representative object drawn from a specified distribution. Understanding
exact complexity provides a basic reference for these tasks. Beyond
individual problems, a central objective is to classify which families
admit polynomial-time evaluation and which are $\shP$-hard.

A substantial classification theory has developed for counting under
local constraints. Graph homomorphisms count vertex assignments
compatible with prescribed pairwise interactions; counting constraint
satisfaction problems ($\#\mathrm{CSP}$) allow more general local
relations or weights; Holant problems place local functions at vertices
and sum over assignments to edges. Dichotomy theorems for graph
homomorphisms and partition functions extend from unweighted graphs
to nonnegative, signed, and algebraic complex weights
\cite{DGHom,BulatovGrohe,GGJT,CCLHom}. For $\#\mathrm{CSP}$, the
Boolean unweighted classification \cite{CreignouHermann} developed into
finite-domain classifications \cite{BulatovCSP,DyerRicherby} and weighted
extensions \cite{CCLCSP}. Cai and Chen proved a dichotomy for every
fixed finite constraint language with algebraic complex weights over
an arbitrary finite domain \cite{CaiChen}. Liu and Meng proved that
their tractability criterion is decidable \cite{LM26Block}.
Boolean Holant classifications cover freely available unary functions
\cite{CLXHolant}, symmetric complex-valued functions \cite{CGW},
and arbitrary real-valued functions \cite{ShaoCai}. Liu and Meng
classified complex Boolean Holant with binary disequality
\cite{LM26Disequality}, and Liu, Meng, and Wang proved a full
dichotomy for Boolean Holant with algebraic complex weights
\cite{LMW26Holant}. On a three-element domain, Cai and Ihm classified
$\mathrm{Holant}^{*}$ for sets of symmetric real-valued functions
\cite{CaiIhm}. The star means that all unary functions are freely
available. These results show how a fixed collection of local rules
controls complexity as the input interaction network varies.

A different source of counting problems starts with aggregate data:
row and column sums, or the degrees of labelled vertices. The task is
to count all configurations realizing those data. Global cardinality
constraints have their own complexity theory \cite{BulatovMarx}.
In the matrix problems below, the local weight rule is fixed, but
the input specifies a sum constraint for each row and column.
The network classifications above do not by themselves determine
the complexity of these counts.

The first problem counts binary matrices with specified row and column
sums. For $\mathbf r\in\NN^m$ and $\mathbf c\in\NN^n$, put
\begin{equation}\label{eq:intro-binary}
 \BT(\mathbf r,\mathbf c)
 =\#\{A\in\{0,1\}^{m\times n}:A\one_n=\mathbf r,
                        A^{\mathsf T}\one_m=\mathbf c\}.
\end{equation}
Here $\NN=\{0,1,\ldots\}$, $\one_s$ is the all-one column vector of
length $s$, $A^{\mathsf T}$ is the transpose, and $\#$ denotes
cardinality. Rows and columns are labelled. Equivalently, this counts
simple bipartite graphs on specified left and right vertex sets with
degree lists $\mathbf r$ and $\mathbf c$. Miller and Harrison
identified the general exact complexity as an open question and
gave exact counting and sampling algorithms with polynomial bounds
for a fixed maximum column sum \cite[Section 2 and Theorem 3.3]{MillerHarrison}.
Sampling has also
been studied through degree-preserving switches: Mikl\'os, Erd\H{o}s,
and Soukup prove rapid mixing when all degrees on one specified side
are equal \cite[Theorem 1.1]{MES}. We also consider exact counting
under this restriction.

Allowing nonnegative integer entries gives the second problem,
\begin{equation}\label{eq:intro-ct}
 \CT(\mathbf r,\mathbf c)
 =\#\{A\in\NN^{m\times n}:A\one_n=\mathbf r,
                         A^{\mathsf T}\one_m=\mathbf c\}.
\end{equation}
Such contingency tables occur in statistical inference with fixed
summaries, including the conditional-sampling framework of Diaconis
and Sturmfels \cite{DiaconisSturmfels}. Their algorithmic literature
includes approximate counting and sampling for two or a fixed number
of rows \cite{DyerGreenhill,CryanDyer,CDGJM}, randomized
quasipolynomial approximate counting in the total sum $N$ under smooth
margins \cite{BLSY}, and exact uniform sampling under sparsity
conditions \cite{AGW}. We ask for exact counts with \emph{unary}
margins: when $N=\sum_{i=1}^m r_i=\sum_{j=1}^n c_j$, the input length is
$\Theta(m+n+N)$. This encoding is essential. The two-row hardness
theorem of Dyer, Kannan, and Mount permits binary-encoded margins
\cite[Theorem 1]{DKM}, whereas for two rows a dynamic program computes
the count in time polynomial in $n+N$. Pak and Chan--Pak recorded unary
contingency-table hardness as a conjecture
\cite[Section 13.4]{Pak} and~\cite[Example 5.4]{ChanPak}. The passage from
binary entries to arbitrary entries enlarges the set of realizations;
it does not make one exact count recover the other automatically.

The third problem gives only a degree list $\mathbf d\in\NN^v$ and asks
for the number of labelled simple graphs realizing it:
\begin{equation}\label{eq:intro-graph}
 \operatorname{Gr}(\mathbf d)
 =\#\{G\text{ simple on }[v]:\deg_G(i)=d_i\ (i\in[v])\},
 \qquad [v]=\{1,\ldots,v\}.
\end{equation}
A simple graph has neither loops nor multiple edges, and $\deg_G(i)$
is the number of edges incident with vertex $i$. Unlike the bipartite
problem, no vertex partition restricts the allowed edges. Degree
sequences are central to random graph generation and enumeration:
Greenhill surveys sampling methods \cite{GreenhillSurvey}, switch-chain
theory treats graph and bipartite degree families under stability
hypotheses \cite{SwitchUnified}, and asymptotic enumeration extends
to related sparse multigraph models \cite{GreenhillMcKay}.
Pak conjectured that computing the exact number of realizations
is $\shP$-complete \cite[Section 13.5(4)]{Pak}.
The input here is the degree list itself; there is no additional host
graph specifying which edges may be used.

These three questions share a common form: choose a value at each
allowed position and prescribe sums of incident values. In a matrix,
the positions are cells and the sums are margins; in a graph, the
positions are unordered vertex pairs and the sums are degrees.
This common form becomes useful when the local choices are separated
from the sum constraints. We develop an arithmetic framework that
classifies a broad family of matrix counts and transfers its hardness
to graph realizations. The resulting connection also reaches unary
Kostka numbers and Littlewood--Richardson coefficients, whose exact
complexity was conjectured in the same literature
\cite[Section 13.4]{Pak} and~\cite[Example 5.3]{ChanPak}.

\subsection{Model and dichotomy}
Our main result gives a complete dichotomy for every fixed rational
local rule: apart from the rule allowing only zero entries, all such
matrix counts are $\shP$-complete with unary margins. It yields
$\shP$-completeness for all three realization problems above, as well
as for unary Kostka and Littlewood--Richardson coefficients.
The framework is itself a contribution: one replication identity and
one effective arithmetic criterion provide a common hardness mechanism,
with rationality ensuring that the criterion holds throughout the class.

Precisely, fix $F(z)=\sum_{t\ge0}w_tz^t$ with $w_t\in\NN$ and
$w_0=1$. Assign local weight $w_t$ to a cell of value $t$; the weight
of a matrix is the product of its cell weights. Define the partition
function\footnote{The same finite weighted sum naturally defines a
complex-valued model when the local weights are complex. The
classification below concerns nonnegative integer weights.}
\begin{equation}\label{eq:intro-Z}
 Z_F(\mathbf r,\mathbf c)=
 \sum_{\substack{A\in\NN^{m\times n}\\
 A\one_n=\mathbf r,\ A^{\mathsf T}\one_m=\mathbf c}}
 \prod_{i=1}^m\prod_{j=1}^n w_{A_{ij}}.
\end{equation}
For nonnegative integer weights, this also counts coloured matrices:
a cell of value $t$ has $w_t$ colours, chosen independently at each
position. The same rule applies throughout the full rectangle. A
rational rule is a quotient of polynomials with rational coefficients,
regular at zero. The rules
$1+z$ and $(1-z)^{-1}=\sum_{t\ge0}z^t$ give $\BT$ and $\CT$,
respectively; in the latter case every nonnegative entry has weight one.

\begin{theorem}[Rational-rule dichotomy]\label{thm:main}
Let $F\in\Q(z)\cap\Z_{\ge0}[[z]]$ be fixed, with $F(0)=1$.
For explicitly listed unary margins,
\[
 \begin{cases}
 Z_F\in\FP,&F=1,\\
 Z_F\text{ is }\shP\text{-complete},&F\ne1.
 \end{cases}
\]
Completeness uses polynomial-time nonadaptive Turing reductions.
For $F\ne1$, hardness holds even when
\[
 r_i>0\quad(i\in[m]),\qquad c_1=\cdots=c_n>0.
\]
We call these conditions the \emph{column-regular restriction}; the
common column sum may vary with the input.
\end{theorem}

\Needspace{6\baselineskip}
Each fixed $F=P/Q$ defines a separate counting problem. The input
consists only of the two unary margin lists. In particular, the degrees
of $P$ and $Q$ stay fixed as the coefficient index $t$ grows.
Any entry $t$ is bounded by its row sum and hence by the unary input
length. Lemma~\ref{lem:rational-effective} computes $w_t=[z^t]F$
in time polynomial in $t+1$. For $F\ne1$, the difficulty lies in
summing the products of these weights over all matrices with the
prescribed margins.

For rational rules with nonnegative rational weights and
$w_0=1$, the corresponding polynomial-time versus $\shP$-hard
classification follows by normalization
(Remark~\ref{rem:rational-weights}).

\subsection{Consequences}
\begin{corollary}[The two basic margin problems]\label{cor:basic}
Both $\BT$ and unary $\CT$ are $\shP$-complete under the reductions
of Theorem~\ref{thm:main}, including the column-regular restriction.
\end{corollary}
\begin{proof}
For $F(z)=1+z$, \eqref{eq:intro-Z} equals $\BT$; for
$F(z)=(1-z)^{-1}$, it equals $\CT$. Apply
Theorem~\ref{thm:main}.
\end{proof}

The binary conclusion is equivalently a completeness theorem for
bipartite degree realizations, including the case where all vertices
on one side have equal degree. The next consequence removes the
bipartite restriction on the graphs being counted.

\begin{corollary}[Simple graphs with prescribed degrees]\label{cor:intro-graphs}
The function $\operatorname{Gr}(\mathbf d)$ is $\shP$-complete under
polynomial-time nonadaptive Turing reductions. Hardness holds even
for degree lists for which every realization is a split graph,
that is, its vertices can be partitioned into a clique and an
independent set. The degree sequence is listed entry by entry, and
the result holds whether its entries are encoded in unary or binary.
\end{corollary}
\begin{proof}
Take $S=\{0,1\}$ in Theorem~\ref{thm:graphs}. The prescribed degrees
force a clique on the row vertices and an independent set on the
column vertices. The edges between these sets encode exactly the
original binary table. The degree list has polynomial size even in
unary, and guessing the edge set and checking the degrees works
for either encoding.
\end{proof}

Theorem~\ref{thm:graphs} also covers any fixed finite edge alphabet
with at least two values and symmetric matrices whose diagonal
entries are allowed and counted once.

The algebraic applications concern tableau counts. A Kostka number
counts semistandard tableaux with a prescribed shape and content;
Littlewood--Richardson coefficients are the coefficients in products
of Schur functions and have a tableau counting rule. Appendix~\ref{sec:algebra}
defines these objects and the needed identities \cite{Macdonald}.
Narayanan's binary-encoded hardness results distinguish the unary
questions explicitly \cite{Narayanan}. Corollary~\ref{cor:algebra}
proves unary $\shP$-completeness even for rectangular Kostka shapes,
and for Littlewood--Richardson instances with a rectangular lower
partition and a skew diagram whose rows occupy disjoint column
intervals. The constructions preserve counts exactly and keep all
partition sizes polynomial in the unary matrix input length.

The same classification covers every fixed ultimately periodic entry
set (Corollary~\ref{cor:alphabets}), including finite alphabets studied
in bounded-table enumeration \cite{Shapiro}. The effective criterion
also gives hardness for positive Euler products, such as the integer
partition generating function (Theorem~\ref{thm:euler}). A separate
replication theorem extends the framework to each fixed array
dimension with one-coordinate margins (Theorem~\ref{thm:higher} and
Corollary~\ref{cor:higher}). A one-coordinate margin fixes one
coordinate and sums over all others; these differ from the
two-coordinate margins in the three-way hardness results of
De Loera and Onn \cite{DeLoeraOnn}.

\Needspace{8\baselineskip}
\paragraph*{Independent work.}
An earlier version of this paper was submitted to STACS 2027 on
October~12, 2026. In an independent preprint posted on November~26,
2026, Panova~\cite{Panova26} proved $\shP$-completeness for counting
binary and nonnegative integer matrices with unary margins, and for
unary Kostka numbers and Littlewood--Richardson coefficients.
Her replication congruences coincide with the special cases $F=1+z$
and $F=(1-z)^{-1}$ of Theorem~\ref{thm:replication}.

\subsection{Proof idea}
We reduce unary distinct balanced \#\textsc{3-Partition} to matrix
counting. The input gives $k=3q$ distinct positive item sizes
$a_1,\ldots,a_k$ and a target $B$, all in unary, with
$\sum_i a_i=qB$ and $B/4<a_i<B/2$. We must count partitions into
$q$ unordered triples of sum $B$. Write $U(\mathbf a,B)$ for this count.
The bounds on the item sizes force every bin of weight $B$ to contain
exactly three items.

Let $T(\mathbf a,\mathbf b)$ count assignments of the items to labelled
bins of prescribed positive totals $b_1,\ldots,b_q$. For example, the sizes
$9,10,11,12,13,15$ admit just one partition into triples of sum $35$,
namely $\{9,11,15\}$ and $\{10,12,13\}$. Either triple can go in
the first bin, so $T(\mathbf a,(35,35))=2$. In general,
\[
 T(\mathbf a,B\one_q)=q!\,U(\mathbf a,B).
\]

\paragraph*{How can a row represent an indivisible item?}
A matrix can split a row sum among several columns. For instance, a row
of sum $3$ in a nonnegative integer table can be $(1,2)$. With $x_j$
recording the weight in column $j$ and $F(z)=(1-z)^{-1}$, the four
possible rows contribute
\[
 [t^3]F(tx_1)F(tx_2)=x_1^3+x_1^2x_2+x_1x_2^2+x_2^3.
\]
Only the two pure powers send the entire item to one bin.
Taking the formal logarithm before extracting the coefficient gives
\[
 [t^3]\log\bigl(F(tx_1)F(tx_2)\bigr)
 =[t^3]\bigl(\log F(tx_1)+\log F(tx_2)\bigr)
 =\tfrac13(x_1^3+x_2^3).
\]
For any local rule, write $\kappa_a=[z^a]\,zF'(z)/F(z)$.
The same calculation for a row of sum $a$ and $q$ columns gives
$(\kappa_a/a)\sum_j x_j^a$. Choosing one power per row and extracting
the prescribed bin totals counts exactly the assignments in $T$,
up to the product of these factors.

\paragraph*{How can a matrix count give us this logarithm?}
Choose a prime $p$ larger than every margin and repeat each row and
column margin $p$ times. If the original matrix has $k$ rows, the
replicated count is divisible by $p^k$ (Lemma~\ref{lem:exclusion}).
We divide in the integers before taking the remainder modulo $p$.
Cyclic symmetry then lets us merge the $p$ copies of each column
modulo $p$ (Lemma~\ref{lem:compression}). This gives a factor
$G(t)^p$ in the row calculation, where $G(t)=\prod_j F(tx_j)$.
For $0<a<p$, Lemma~\ref{lem:binomial} gives
\[
 \frac{[t^a]G(t)^p}{p}\equiv[t^a]\log G(t)\pmod p.
\]
Each row group contributes a minus sign from the subtraction in
\eqref{eq:Q-evaluation}. Write $\mathbf a^{[p]}$ for the list repeating
each entry $p$ times. Theorem~\ref{thm:replication} gives
\begin{equation}\label{eq:intro-congruence}
 p^k\mid Z_F(\mathbf a^{[p]},\mathbf b^{[p]}),\qquad
 \frac{Z_F(\mathbf a^{[p]},\mathbf b^{[p]})}{p^k}
 \equiv(-1)^kT(\mathbf a,\mathbf b)
          \prod_{i=1}^k\frac{\kappa_{a_i}}{a_i}\pmod p.
\end{equation}

\paragraph*{What if the multiplier vanishes?}
For $F(z)=1+z^2$, the odd-indexed $\kappa_a$ vanish, whereas
$\kappa_{2a}=2(-1)^{a-1}$ for $a\ge1$. Doubling every item size
and the target preserves the valid triples and avoids all zeros.
For every nonconstant rational rule, Lemma~\ref{lem:rational-period}
gives fixed $M,s$ with $\kappa_{Mt+s}\ne0$ for all $t\ge1$.
We replace $a_i$ by $Ma_i+s$ and $B$ by $MB+3s$. The shift
appears three times in the new target because each bin contains
three items. The new sizes still satisfy the balanced bounds, so
the valid partitions are unchanged.

We now choose primes larger than the new margins that do not divide
any $\kappa_{Ma_i+s}$. The multiplier is then invertible. Each
matrix-counting query gives the remainder of the adjusted assignment
count modulo one such prime. The Chinese remainder theorem recovers
the exact count, and division by $q!$ gives the original partition
count. All primes and queries are chosen before any answers are read.
Section~\ref{subsec:reconstruction} bounds the query sizes and unary
margin totals by polynomials in the source length.

The reduction needs exact counts. An inverse-polynomial relative-error
estimate generally does not determine even one of the required
remainders. In particular, the binary instances in the column-regular
restriction admit efficient almost-uniform sampling~\cite{MES}.

Two further transfers explain the wider reach of the method.
Matrix RSK~\cite{Knuth} represents a nonnegative table by a pair of
tableaux of a common shape. Column complementation combines this pair
into a rectangular tableau, and a separated-row skew diagram then
realizes its Kostka number as a Littlewood--Richardson coefficient.
These count-preserving constructions have polynomial output size.
For higher-dimensional arrays, a separate group-action argument
establishes the divisibility needed to extend the replication method.

\paragraph*{Organization.}
Section~\ref{sec:prelim} fixes the common notation, local rules,
and arithmetic and orbit-counting tools. Section~\ref{sec:replication}
proves the replication identity. Section~\ref{sec:criterion}
introduces the unary counting source and proves the effective
nonvanishing criterion. Section~\ref{sec:rational} verifies its
hypotheses for rational rules and completes the proof of
Theorem~\ref{thm:main}. Appendix~\ref{app:extensions} treats rational
weights, entry sets, and positive Euler products. Appendix~\ref{sec:graphs}
gives the graph and finite symmetric-alphabet applications.
Appendices~\ref{sec:algebra} and~\ref{sec:higher} give the tableau
and array results.

\section{Preliminaries}\label{sec:prelim}
\subsection{Notation}\label{subsec:encoding}
Write $\N=\{1,2,\ldots\}$, $\NN=\N\cup\{0\}$, and
$[s]=\{1,\ldots,s\}$ for $s\ge1$, with $[0]=\varnothing$.
An empty sum is $0$ and an empty product is $1$.
Write $\mathbf1_E=1$ when a condition $E$ holds and $0$ otherwise.
We set $\binom uv=0$ for integers $v\notin[0,u]$ when $u\ge0$.
The symbols $\Z$, $\Q$, and $\F_p$ denote
the integers, rationals, and the field of residues modulo a prime $p$.
For $\mathbf u=(u_1,\ldots,u_s)\in\NN^s$,
\[
 |\mathbf u|=\sum_{i=1}^s u_i,\quad
 \one_s=(1,\ldots,1),\quad
 \rep{\mathbf u}{p}=(\underbrace{u_1,\ldots,u_1}_{p},\ldots,
                    \underbrace{u_s,\ldots,u_s}_{p}).
\]
For any positive integer $p$, $\mathbf u^{[p]}$ has length $ps$
and sum $p|\mathbf u|$; $p\mathbf u$ instead has length $s$ and
multiplies the component values by $p$.
Dimensions are positive integers. All coordinate positions are
labelled; permuting positions is a bijection, not an identification
of counted objects. A margin pair is valid when
$\mathbf r\in\NN^m$, $\mathbf c\in\NN^n$, and
$|\mathbf r|=|\mathbf c|=N$. Invalid pairs have count zero.
In unary encodings of the margin lists, separators ensure that zero
coordinates still occupy space. The unary input length is therefore
\[
 L(\mathbf r,\mathbf c)=\Theta(m+n+N).
\]
For $u\ge0$ put $\bits(u)=\max\{1,\lceil\log_2(u+1)\rceil\}$;
a sign requires at most one additional bit. Running times count bit
operations. The notation $\poly(L)$ means $L^{O(1)}$, with constants
allowed to depend on a fixed local rule or a fixed dimension.

Malformed inputs have count zero. We use the standard counting class
$\shP$ \cite{Valiant}, with unused witness bits forced to zero.
The class $\FP$ consists of polynomial-time computable functions
with answers written in binary. All $\shP$-hardness and completeness
results use polynomial-time nonadaptive Turing reductions. All
oracle queries are determined before any answers are read.

\subsection{Local rules}\label{subsec:series}
Generating functions record a cell value as an exponent and its local
weight as a coefficient. Section~\ref{sec:replication}
uses this representation to extract a residue of the matrix count.
For a univariate series $H(z)$, the notation $[z^a]H(z)$ means the
coefficient of $z^a$ in $H(z)$. More generally, for indeterminates
$X=(x_1,\ldots,x_s)$ and $\alpha\in\NN^s$, write
$X^\alpha=\prod_{i=1}^s x_i^{\alpha_i}$ and $[X^\alpha]H$ for the
coefficient of $X^\alpha$ in $H$.
We use $R[X]$ and $R[[z]]$ for polynomials and formal power series
over $R$, respectively. All series identities hold coefficientwise.
Define
$\pow{X}{p}=(x_1^p,\ldots,x_s^p)$.

A local rule is a fixed series $F=\sum_{t\ge0}w_tz^t$ with
$w_t\in\NN$ and $w_0=1$, assigning weight $w_t$ to value $t$.
Its integer weights admit the following counting interpretation.
A coloured cell is a pair $(t,u)$ with
$t\in\NN$ and $u\in[w_t]$; if $w_t=0$, no such cell exists.
A cell with entry $t=0$ has exactly one available colour because $w_0=1$.
A coloured matrix is an independent choice of a coloured cell at
every position. Only the numerical cell values enter the margin sums. For all
positive dimensions, $Z_F$ maps a pair in $\NN^m\times\NN^n$ to
the nonnegative integer in \eqref{eq:intro-Z}. With
$X=(x_1,\ldots,x_m)$ and $Y=(y_1,\ldots,y_n)$, equivalently
\begin{equation}\label{eq:coefficient-model}
 Z_F(\mathbf r,\mathbf c)
 =[X^{\mathbf r}Y^{\mathbf c}]\left(\prod_{i=1}^m\prod_{j=1}^n F(x_i y_j)\right).
\end{equation}
Choosing $w_t(x_i y_j)^t$ records a value $t$ in position $(i,j)$:
the exponent of $x_i$ accumulates row $i$, and that of $y_j$
accumulates column $j$. Only $w_t$ with $t\le N$ can contribute.

\begin{definition}[Effective local rule]\label{def:effective}
A local rule is effective if $w_t$ can be computed in $\poly(t+1)$
bit operations. In particular $\bits(w_t)\le\poly(t+1)$.
\end{definition}

Since $F(0)=1$, its formal inverse $F^{-1}=\sum_{n\ge0}v_nz^n$
is uniquely determined by
\[
 v_0=1,\qquad v_n=-\sum_{j=1}^n w_jv_{n-j}\quad(n\ge1).
\]
Thus every $v_n$ is an integer. Define
\begin{align}
 \log F&=\sum_{u\ge1}\frac{(-1)^{u-1}}u(F-1)^u\in z\Q[[z]],\label{eq:logdef}\\
 \frac{zF'(z)}{F(z)}&=\sum_{a\ge1}\kappa_a z^a,\qquad
 \kappa_a=a\,[z^a]\bigl(\log F(z)\bigr)\in\Z.\label{eq:kappa-def}
\end{align}
Here $F'(z)=\sum_{t\ge1}t w_tz^{t-1}$ is the formal derivative.
The integrality of $\kappa_a$ follows from $zF'F^{-1}\in\Z[[z]]$.
The integers $\kappa_a$ are also called big Witt ghost coordinates
\cite[Section 9]{Hazewinkel}.
Coefficient comparison in $F\sum_{a\ge1}\kappa_a z^a=zF'$ gives
\begin{equation}\label{eq:kappa-recurrence}
 \kappa_a=a w_a-\sum_{j=1}^{a-1}\kappa_jw_{a-j}\qquad(a\ge1).
\end{equation}
The condition $F-1\in z\Z[[z]]$ makes each coefficient in
\eqref{eq:logdef} a finite sum. For series of constant term one over
$\Q$, formal differentiation and the zero constant term give
$\log(FG)=\log F+\log G$. In the replication calculation this identity
separates contributions from different column groups.

A rational rule is a local rule represented by $P(z)/Q(z)$ with
$P,Q\in\Q[z]$ and $Q(0)\ne0$.

\subsection{Arithmetic}\label{subsec:arithmetic}
The replication formula extracts information after exact integer
division. We use the following convention to keep that division
distinct from inversion of nonzero residues.
For a prime $p$, let
$\Z_{(p)}=\{u/v:u,v\in\Z,\ p\nmid v\}$.
Here $v^{-1}$ is the multiplicative inverse of the nonzero residue
of $v$ in $\F_p$, and the residue of $u/v$ is $uv^{-1}$.
Congruences of rational expressions use this map from $\Z_{(p)}$
to $\F_p$. Integer quotients by powers of $p$ are formed before
taking residues; their divisibility is proved at each use.

\begin{lemma}\label{lem:binomial}
Let $p$ be a prime, let $h,a$ be integers with $h\ge1$ and $0<a<p$,
and let $G(t)\in1+t\Z[X][[t]]$. Then
\begin{equation}\label{eq:binomial-lemma}
 [t^a]G(t)^{p^h}\in p^h\Z[X],\qquad
 \frac{[t^a]G(t)^{p^h}}{p^h}
 \equiv[t^a]\log G(t)\pmod p.
\end{equation}
\end{lemma}
\begin{proof}
For $1\le u\le a<p$, the identity
$u\binom{p^h}{u}=p^h\binom{p^h-1}{u-1}$ and $\gcd(u,p)=1$
give $p^h\mid\binom{p^h}{u}$. Hence
\[
 \frac1{p^h}\binom{p^h}{u}
 =\frac1u\binom{p^h-1}{u-1}
 \equiv\frac{(-1)^{u-1}}u\pmod p.
\]
Writing $V=G-1\in t\Z[X][[t]]$ yields
\[
 [t^a]G^{p^h}=\sum_{u=1}^a\binom{p^h}{u}[t^a]V^u,
\]
and division by $p^h$ gives \eqref{eq:binomial-lemma} by
\eqref{eq:logdef}. Only denominators $1\le u\le a<p$ occur in this
coefficient of the logarithm, so its reduction modulo $p$ is defined.
\end{proof}

\subsection{Orbit counting}\label{subsec:groups}
Group actions organize equal contributions into orbits. In
Section~\ref{sec:replication} the elements acted on are exponent
vectors; in Appendix~\ref{sec:higher} they are coloured arrays.
For a finite group $G$ acting on a finite set $\Omega$ and
$\omega\in\Omega$, write
\[
 \begin{gathered}
 G\omega=\{g\omega:g\in G\},\qquad
 \Stab_G(\omega)=\{g\in G:g\omega=\omega\},\\
 \Omega^G=\{\omega\in\Omega:g\omega=\omega\ \forall g\in G\}.
 \end{gathered}
\]
These are respectively the orbit of $\omega$, its stabilizer
subgroup, and the set of elements fixed by every group element.
The orbit--stabilizer identity is
$|G\omega|=|G|/|\Stab_G(\omega)|$: the map $g\mapsto g\omega$
has fibres equal to cosets of the stabilizer. An action is free if
every stabilizer contains only the identity. The orbit set
$\Omega/G=\{G\omega:\omega\in\Omega\}$ then has cardinality
$|\Omega|/|G|$. A $p$-group has order a power of $p$. Its non-singleton
orbits have cardinality divisible by $p$, so
\begin{equation}\label{eq:orbit-congruence}
 |\Omega|\equiv|\Omega^G|\pmod p\qquad(G\text{ a }p\text{-group}).
\end{equation}

\section{An integer replication quotient}\label{sec:replication}
The goal is to extract a count of whole-weight assignments from
tables whose rows may distribute their weight over many columns.
Repeating rows first exposes a known power of $p$ in the count;
cyclic symmetry among repeated columns then identifies the residue
of the quotient. Here $F$ is any local rule.

For positive vectors $\mathbf a\in\N^k$, $\mathbf b\in\N^q$ with
$|\mathbf a|=|\mathbf b|$, put
\begin{equation}\label{eq:assignment}
 T(\mathbf a,\mathbf b)=
 \#\left\{f:[k]\to[q]:\sum_{\substack{i\in[k]\\f(i)=j}}a_i=b_j\quad(j\in[q])\right\}.
\end{equation}
Thus $0\le T\le q^k$.

For $a\in\NN$ and $Y=(y_1,\ldots,y_n)$, define
\begin{equation}\label{eq:H}
 H_a(Y)=[t^a]\prod_{j=1}^nF(ty_j)
 =\sum_{\substack{\alpha\in\NN^n\\|\alpha|=a}}
   \left(\prod_{j=1}^n w_{\alpha_j}\right)Y^\alpha.
\end{equation}
A monomial $Y^\alpha$ in $H_a$ represents one row of sum $a$;
its coefficient counts the colour choices in that row. Consequently
$H_a\in\Z[Y]$ is homogeneous of degree $a$ and symmetric, and
\begin{equation}\label{eq:row-coefficient}
 Z_F(\mathbf r,\mathbf c)=[Y^{\mathbf c}]\prod_{i=1}^m H_{r_i}(Y).
\end{equation}

\begin{theorem}\label{thm:replication}
Let $\mathbf a\in\N^k$, $\mathbf b\in\N^q$, and
$|\mathbf a|=|\mathbf b|$.

For every prime
$p>\max(a_1,\ldots,a_k,b_1,\ldots,b_q)$, set
$Z_p=Z_F(\rep{\mathbf a}{p},\rep{\mathbf b}{p})$. Then
\begin{equation}\label{eq:main-congruence}
 \boxed{p^k\mid Z_p,\qquad
 \frac{Z_p}{p^k}\equiv(-1)^kT(\mathbf a,\mathbf b)
                  \prod_{i=1}^k\frac{\kappa_{a_i}}{a_i}\pmod p.}
\end{equation}
The congruence also holds when some $\kappa_{a_i}=0$.
\end{theorem}

We need to divide by $p^k$ and then identify the quotient modulo $p$.
Reducing the count modulo $p$ at the outset would lose all this
information. Lemma~\ref{lem:exclusion} extracts a factor of $p$ from
each row group and expresses the quotient as a coefficient of an
integer polynomial. Its variables still distinguish the $p$ copies of
each column. Merging them would ordinarily admit extra terms, since
only the total exponent in a group would be fixed.
Lemma~\ref{lem:compression} shows that these extra terms occur in
orbits of size divisible by $p$. We can therefore merge the copies
modulo $p$ and use Lemma~\ref{lem:binomial} to separate the bins.

For $H\in\Z[X]$, the Frobenius congruence and its integer quotient are
\begin{equation}\label{eq:frobenius}
 H(X)^p\equiv H(\pow{X}{p})\pmod p,\qquad
 \Delta_pH=\frac{H(X)^p-H(\pow{X}{p})}{p}\in\Z[X].
\end{equation}
Indeed, $(U+V)^p\equiv U^p+V^p\pmod p$ and $c^p\equiv c\pmod p$
for $c\in\Z$.

\begin{lemma}\label{lem:exclusion}
Use variables $Y=(y_{j,s})_{j\in[q],s\in\F_p}$ and, for $a\in\N$, set
\[
 Q_a(Y)=\Delta_p H_a(Y)
       =\frac{H_a(Y)^p-H_a(\pow{Y}{p})}{p}\in\Z[Y].
\]
Then the following identity holds in $\Z$:
\begin{equation}\label{eq:exact-division}
 Z_p=p^k[Y^{\rep{\mathbf b}{p}}]\prod_{i=1}^k Q_{a_i}(Y).
\end{equation}
\end{lemma}
\begin{proof}
For $a_i>0$, every monomial $Y^\gamma$ of
$H_{a_i}(\pow{Y}{p})$ has some $\gamma_{j,s}\ge p$.
Every exponent in $Y^{\rep{\mathbf b}{p}}$ equals a number $b_j<p$.
Since all other polynomial exponents are nonnegative, a term using
any $H_{a_i}(\pow{Y}{p})$ cannot contribute to the target coefficient.
Only the $pQ_{a_i}$ term remains from each of the $k$ original row
groups, giving
\begin{align*}
 Z_p
 &=[Y^{\rep{\mathbf b}{p}}]\prod_{i=1}^k H_{a_i}(Y)^p\\
 &=[Y^{\rep{\mathbf b}{p}}]
   \prod_i\bigl(H_{a_i}(\pow{Y}{p})+pQ_{a_i}(Y)\bigr)\\
 &=p^k[Y^{\rep{\mathbf b}{p}}]\prod_iQ_{a_i}(Y).\qedhere
\end{align*}
\end{proof}

\begin{lemma}\label{lem:compression}
Let $\rho:\Z[Y]\to\Z[X]$ be defined by
$\rho(y_{j,s})=x_j$, where $X=(x_1,\ldots,x_q)$.
If $H\in\Z[Y]$ is invariant under the cyclic permutation
$y_{j,s}\mapsto y_{j,s+1}$ for each $j\in[q]$, then
\begin{equation}\label{eq:compression}
 [Y^{\rep{\mathbf b}{p}}]H
 \equiv[X^{p\mathbf b}]\rho(H)\pmod p.
\end{equation}
\end{lemma}
\begin{proof}
The substitution $\rho$ forgets positions inside each column group
and keeps only its total exponent. Write
$H=\sum_{\gamma\in\NN^{q\times p}}h_\gamma Y^\gamma$ and
\[
 \Gamma=\{\gamma\in\NN^{q\times p}:\sum_{s\in\F_p}\gamma_{j,s}=pb_j
                                      \ (j\in[q])\}.
\]
The group $C=(\F_p)^q$ independently rotates the $q$ rows of
$\gamma$.
Invariance gives $h_{c\gamma}=h_\gamma$ for $c\in C$, whereas
\[
 \Gamma^C=\{\gamma\in\Gamma:\gamma_{j,s}=b_j
                  \ \forall(j,s)\in[q]\times\F_p\}.
\]
Every other orbit has cardinality divisible by $p$ and a constant
integer coefficient $h_\gamma$, so its total contribution vanishes
modulo $p$, regardless of the coefficient's sign. Hence
\[
 [X^{p\mathbf b}]\rho(H)=\sum_{\gamma\in\Gamma}h_\gamma
 \equiv h_{\rep{\mathbf b}{p}}
 =[Y^{\rep{\mathbf b}{p}}]H\pmod p.\qedhere
\]
\end{proof}

\begin{proof}[Proof of Theorem~\ref{thm:replication}]
Lemma~\ref{lem:exclusion} proves $p^k\mid Z_p$. Define
\[
 E_a(X)=\rho(H_a)=[t^a]\prod_{j=1}^qF(tx_j)^p,
 \qquad P_a(X)=\sum_{j=1}^q x_j^a.
\]
For $0<a<p$, Lemma~\ref{lem:binomial} with $h=1$ gives
\begin{equation}\label{eq:E-evaluation}
 E_a\in p\Z[X],\qquad
 E_a/p\equiv[t^a]\sum_{j=1}^q\log F(tx_j)
           =\frac{\kappa_a}{a}P_a(X)\pmod p.
\end{equation}
Each pure power in \eqref{eq:E-evaluation} assigns all of weight
$a$ to a single bin. To see which terms survive in $\rho(Q_a)$,
recall that the numerator of $Q_a$ is a difference. Its first term
contributes $E_a^p/p\in p^{p-1}\Z[X]\subseteq p\Z[X]$, even for $p=2$.
Only the subtracted term remains modulo $p$, giving
\begin{equation}\label{eq:Q-evaluation}
 \rho(Q_a)
 =\frac{E_a(X)^p-E_a(\pow{X}{p})}{p}
 \equiv-\frac{\kappa_a}{a}P_a(\pow{X}{p})\pmod p.
\end{equation}
Each $Q_a$ is invariant under the permutations of
Lemma~\ref{lem:compression}. Applying that lemma to the integer
polynomial $\prod_{i=1}^k Q_{a_i}$ yields
\begin{align*}
 \frac{Z_p}{p^k}
 &\equiv[X^{p\mathbf b}]\prod_i\rho(Q_{a_i})\\
 &\equiv(-1)^k\prod_i\frac{\kappa_{a_i}}{a_i}
             [X^{p\mathbf b}]\prod_iP_{a_i}(\pow{X}{p})\\
 &=(-1)^k\prod_i\frac{\kappa_{a_i}}{a_i}
             [X^{\mathbf b}]\prod_iP_{a_i}(X)\\
 &=(-1)^k\prod_i\frac{\kappa_{a_i}}{a_i}
             T(\mathbf a,\mathbf b)\pmod p.
\end{align*}
The last equality expands the product by functions $f:[k]\to[q]$:
choosing $x_{f(i)}^{a_i}$ in factor $i$ gives exponent $b_j$
exactly when $\sum_{i\in[k],\,f(i)=j}a_i=b_j$. This identifies the residue
with the original assignment count.
\end{proof}

\begin{remark}\label{rem:replication-transpose}
Transposition gives $Z_F(\mathbf r,\mathbf c)=Z_F(\mathbf c,\mathbf r)$,
but $T(\mathbf a,\mathbf b)$ counts assignments in one direction.
Applying Theorem~\ref{thm:replication} after interchanging the margin
lists divides the same count $Z_p$ by $p^q$ instead of $p^k$ and
extracts $T(\mathbf b,\mathbf a)$. In particular,
$p^{\max(k,q)}\mid Z_p$. If $k<q$, positivity of every $b_j$ gives
$T(\mathbf a,\mathbf b)=0$, and $p^q\mid Z_p$ ensures that
$Z_p/p^k\equiv0\pmod p$, as required by the original formula.
\end{remark}

For the binary rule $F=1+z$, $\kappa_a=(-1)^{a-1}$. Writing
$S=|\mathbf a|$, the multiplier in Theorem~\ref{thm:replication}
becomes $(-1)^S/\prod_i a_i$, with the same $Z_{01}$ and repetition
notation as in the binary formulation. For $F=(1-z)^{-1}$,
$\kappa_a=1$, and the multiplier is $(-1)^k/\prod_i a_i$.
The substitution $\rho$ is used only to prove the count identity;
the oracle instances remain full rectangular matrices with the
original fixed rule $F$.

\section{An effective nonvanishing criterion}\label{sec:criterion}
Theorem~\ref{thm:replication} determines a residue of the assignment
count once its multiplier can be inverted. We use a unary numerical
partition source, transform its weights to avoid zero coefficients,
and reconstruct its count from several prime residues.

\subsection{Counting source}\label{subsec:source}
The reduction starts from numerical three-partitions. Their unary size ensures that replication can use
primes larger than all source weights without an exponential increase.
A distinct balanced three-partition instance is
\begin{equation}\label{eq:source-promise}
 \begin{gathered}
 k=3q,\quad B\in\N,\quad a_1,\ldots,a_k\in\N\text{ pairwise distinct},\\
 \sum_{i=1}^k a_i=qB,\qquad B/4<a_i<B/2\quad(i\in[k]).
 \end{gathered}
\end{equation}
with all numbers unary. Distinctness will be used in the array
extension in Appendix~\ref{sec:higher}. The external counting source
uses unordered groups: let $U(\mathbf a,B)$ count partitions of
$[k]$ into $q$ unordered three-element subsets, each of weight $B$.
Labelling these groups gives the assignment count
\begin{equation}\label{eq:source-labels}
 T(\mathbf a,B\one_q)=q!\,U(\mathbf a,B).
\end{equation}

\begin{lemma}\label{lem:source}
The function $U$ on \eqref{eq:source-promise} is $\shP$-complete.
\end{lemma}
\begin{proof}
Theorem~3 of \cite{Tetris} (Theorem~3.3 in its full version)
establishes strong ASP-completeness of three-partition with distinct
integers: its reductions are polynomial-time bijections of solution
sets, with polynomially bounded numerical values. The proof proceeds
from 3SAT through Positive 1-in-3SAT and tripartite edge-disjoint
triangle partition to distinct numerical three-dimensional matching,
then to distinct three-partition.

The Boolean-to-graph construction fixes each gadget uniquely once
the satisfying assignment is chosen. The numerical construction maps
edges injectively to integers and identifies admissible triples with
triangles. Its final conversion scales the three numerical types by
$8$ and adds offsets $1,2,-3$, respectively; residues modulo $8$
force one number of each type in a target triple. These operations
preserve distinctness and the unordered sets of triples. Thus the
solution convention agrees with $U$, with no group-labelling factor.
For the numerical construction's polynomially bounded parameter $Q$,
there are $O(Q^2)$ numbers of magnitude $O(Q^6)$, giving unary length
$O(Q^8)$; the final scaling and offsets preserve polynomial size.

We supply the balanced interval explicitly by a common translation.
For distinct intermediate weights $v_1,\ldots,v_k>0$ and triple sum
$B_0$, set
\[
 V=\max_{1\le i\le k}v_i,\quad C=B_0+2V+1,\quad
 a_i=v_i+C\ (i\in[k]),\quad B=B_0+3C.
\]
For every three-element $I\subseteq[k]$,
\[
 \sum_{i\in I}a_i=B\Longleftrightarrow\sum_{i\in I}v_i=B_0,
\quad 4a_i-B=4v_i+C-B_0>0,
\quad B-2a_i=B_0+C-2v_i>0.
\]
The translation supplies the strict interval in
\eqref{eq:source-promise} explicitly. It preserves distinctness and
polynomial unary size. Membership in $\shP$ uses a certificate with
each triple sorted, and triples ordered by their least indices;
each unordered partition has exactly one such certificate.
\end{proof}

\subsection{Hardness criterion}\label{subsec:reconstruction}
The coefficients $\kappa_a$ need not all be nonzero. For example,
\[
 F(z)=\frac{1+z}{1-z}
 \quad\Longrightarrow\quad
 \kappa_a=\begin{cases}2,&a\text{ odd},\\0,&a\text{ even}.\end{cases}
\]
Replacing each source number $a_i$ by $2a_i+1$ avoids these zeros.
For a triple, the original sum is $B$ exactly when the transformed
sum is $2B+3$. Under the source bounds in
\eqref{eq:source-promise}, a subset of transformed sum $2B+3$ must
still contain exactly three elements. The affine transformation in
Theorem~\ref{thm:criterion} generalizes this observation.

We first bound all coefficients and oracle-answer lengths, then
choose sufficiently many small primes avoiding the required
$\kappa_a$ and apply the Chinese remainder theorem.

\begin{lemma}\label{lem:bounds}
Let $F$ be effective in the sense of Definition~\ref{def:effective}.
Then $Z_F\in\shP$. For every $A\in\NN$, the integers
$\kappa_1,\ldots,\kappa_A$ are computable in $\poly(A+1)$ bit
operations. On margins of total $N$, the answer $Z_F(\mathbf r,\mathbf c)$
has $\poly(m+n+N)$ bits.
\end{lemma}
\begin{proof}
For $W=\max(1,w_1,\ldots,w_A)$, the coefficient of $(F-1)^u$
in degree $a$ has one term for each ordered decomposition of $a$
into $u$ positive parts. There are $\binom{a-1}{u-1}$ such
decompositions, so the logarithm expansion gives
\begin{equation}\label{eq:kappa-bound}
 |\kappa_a|\le a\sum_{u=1}^a W^u\binom{a-1}{u-1}
             =aW(1+W)^{a-1}\qquad(1\le a\le A).
\end{equation}
Thus $\bits(|\kappa_a|)=O(\log(A+1)+A\log(W+1))=\poly(A+1)$.
The $O(A^2)$ operations in \eqref{eq:kappa-recurrence} have
polynomial bit complexity.

For margins of total $N$, compute $W_N=\max(1,w_0,\ldots,w_N)$.
For every cell guess a value $t\in\{0,\ldots,N\}$ and a colour
$u\in[w_t]$, using
fixed widths $\bits(N)$ and $\bits(W_N)$; reject out-of-range values
and incorrect margins. Each coloured matrix has exactly one accepted
encoding. Witness length is
$mn\bigl(\bits(N)+\bits(W_N)\bigr)=\poly(m+n+N)$.
Moreover
\begin{equation}\label{eq:answer-bound}
 Z_F(\mathbf r,\mathbf c)\le((N+1)W_N)^{mn},
 \qquad \bits(Z_F)=\poly(m+n+N).\text{\qedhere}
\end{equation}
\end{proof}

\begin{theorem}\label{thm:criterion}
Suppose $F$ is effective and there are fixed integers $M\ge1$, $s\ge0$
such that
\begin{equation}\label{eq:nonzero-progression}
 \kappa_{Mt+s}\ne0\qquad(t\in\N).
\end{equation}
Then $Z_F$ is $\shP$-complete for unary margins, even under the
column-regular restriction.
\end{theorem}
\begin{proof}
Lemma~\ref{lem:bounds} establishes membership in $\shP$, so it remains
to prove $\shP$-hardness. By Lemma~\ref{lem:source}, it suffices to
recover $U(\mathbf a,B)$ for source instances satisfying
\eqref{eq:source-promise}. With $M,s$ as in the hypothesis, put
\begin{equation}\label{eq:affine-map}
 a_i'=Ma_i+s,\qquad B'=MB+3s,\qquad S'=\sum_{i=1}^k a_i'=qB'.
\end{equation}
Since $M\ge1$ and $s\ge0$, the transformed weights remain positive
and pairwise distinct. The transformation also preserves the balanced interval and the
three-element sums: for $i\in[k]$ and $I\subseteq[k]$ with $|I|=3$,
\begin{align*}
 4a_i'-B'&=M(4a_i-B)+s>0,\\
 B'-2a_i'&=M(B-2a_i)+s>0,\\
 \sum_{i\in I}a_i'=B'
 &\Longleftrightarrow\sum_{i\in I}a_i=B.
\end{align*}
Every subset of sum $B'$ has exactly three elements. Consequently
\begin{equation}\label{eq:affine-count}
 T'=T(\mathbf a',B'\one_q)=q!\,U(\mathbf a,B),\qquad
 0\le T'\le q^k.
\end{equation}
Every integer $\kappa_{a_i'}$ is nonzero by
\eqref{eq:nonzero-progression}.

We choose primes exceeding the transformed margins, avoiding the
nonzero $\kappa_{a_i'}$, and with product greater than $q^k$.
Let $L$ be the unary source length. Since $M,s$ are fixed,
$k,q,B',S'=\poly(L)$. Compute all required $\kappa_{a_i'}$, and put
\[
 H=\max\{B',a_1',\ldots,a_k',q,2\},\quad
 C=\sum_{i=1}^k\bits(|\kappa_{a_i'}|),\quad J=H+C+k.
\]
Lemma~\ref{lem:bounds} gives $H,C,J=\poly(L)$. The nonzero product
$\prod_{i=1}^k\kappa_{a_i'}$ has at most $C$ distinct prime divisors.
Among the first $J$ primes, at most $H$ are at most $H$, and at most
$C$ divide this product. Choose $k$ remaining primes
$p_1,\ldots,p_k$. Thus
\begin{equation}\label{eq:good-primes}
 p_j>H,\quad p_j\nmid\prod_i\kappa_{a_i'},\quad
 p_j=O(J\log(J+2))=\poly(L).
\end{equation}
The $j$th prime is $O(j\log(j+2))$ \cite[Theorem 3]{Rosser}; all
primes through a bound $B$ can be generated by a sieve in $\poly(B)$
bit operations.
A sieve followed by divisibility tests therefore constructs the
selected primes in $\poly(L)$ time; no factorization is needed.

For each $j\in[k]$, query
\[
 z_j=Z_F(\rep{\mathbf a'}{p_j},B'\one_{qp_j}).
\]
Theorem~\ref{thm:replication} gives the integer quotient $z_j/p_j^k$
and the residue
\begin{equation}\label{eq:CRT-residue}
 T'\equiv(-1)^k
       \left(\prod_i a_i'\right)
       \left(\prod_i\kappa_{a_i'}\right)^{-1}
       \frac{z_j}{p_j^k}\pmod{p_j}.
\end{equation}
The inverses exist by \eqref{eq:good-primes}. Since
$0\le T'\le q^k<\prod_{j=1}^k p_j$, the Chinese remainder theorem
(CRT) recovers $T'$ uniquely in time polynomial in the total bit
length of the primes. Dividing $T'$ by $q!$ gives $U(\mathbf a,B)$.

The size and arithmetic bounds are explicit:
\begin{equation}\label{eq:query-ledger}
 \begin{aligned}
 m_j&=kp_j,& n_j&=qp_j,& N_j&=p_jS',\\
 L_j&=O(p_j(k+q+S'))=\poly(L),&&
 \bits(p_j^k)&=O(k\log p_j).
 \end{aligned}
\end{equation}
Equation~\eqref{eq:answer-bound} bounds $\bits(z_j)$ polynomially in
$L_j$. Therefore every query and every postprocessing operation has
polynomial bit complexity. The primes and all queries depend only on
the source instance, so the reduction is nonadaptive.
\end{proof}

\begin{remark}\label{rem:zero}
For $F=(1-z)^{-1}$, every queried margin pair is feasible. If $T'=0$,
\eqref{eq:main-congruence} yields $p_j^{k+1}\mid z_j$, not $z_j=0$.
The reduction uses integer divisibility and residues rather than a
feasibility test. The common column sum $B'$ varies with the input;
it is not a fixed numerical constant.
\end{remark}

\subsection{Rational rules}\label{sec:rational}
To prove Theorem~\ref{thm:main}, we verify the two hypotheses of
Theorem~\ref{thm:criterion}. Rationality gives both a short recurrence
for computing the coefficients and a nonzero periodic subsequence
after reduction modulo a fixed prime, using an invertible recurrence
on a finite state space.

\begin{lemma}\label{lem:rational-effective}
If $F\in\Q(z)\cap\Z[[z]]$ is fixed and regular at zero, its
coefficients through degree $A$ have $O(A+1)$ bits and can be computed
in $\poly(A+1)$ bit operations.
\end{lemma}
\begin{proof}
Write $F=P/Q$ with fixed $P,Q\in\Z[z]$, $Q(0)=q_0\ne0$.
Write $P=\sum_{n\ge0}p_nz^n$, with only finitely many nonzero $p_n$,
and $Q=\sum_{j=0}^e q_jz^j$, where $e=\deg Q$.
For $w_n=[z^n]F$ and $n\in\NN$, we have
\[
 q_0w_n=p_n-\sum_{j=1}^{\min(e,n)}q_jw_{n-j}.
\]
Division by $q_0$ is exact. Past the fixed degree of $P$, induction
with $R>1+\sum_{j=1}^e|q_j/q_0|$ gives $|w_n|\le C_1R^n$ for a
fixed $C_1$. The fixed-order recurrence therefore has polynomial bit
complexity.
\end{proof}

\Needspace{7\baselineskip}
\begin{lemma}\label{lem:rational-period}
For every nonconstant fixed $F\in\Q(z)\cap\Z[[z]]$ with $F(0)=1$,
there exist effectively determined constants $M\ge1$, $s\ge1$ with
$\kappa_{Mt+s}\ne0$ for all $t\in\NN$.
\end{lemma}
\begin{proof}
Choose $P,Q\in\Z[z]$ with $F=P/Q$ and $P(0)=Q(0)=c\ne0$.
Let
\[
 D=\deg(PQ),\quad PQ=\sum_{j=0}^D h_jz^j,\quad
 R(z)=z(P'Q-PQ').
\]
Since $F$ is nonconstant in characteristic zero,
\[
 D\ge1,\quad h_0=c^2\ne0,\quad h_D\ne0,\quad
 R\ne0,\quad R(0)=0,\quad\deg R\le D.
\]
The identity $(PQ)\sum_{a\ge1}\kappa_az^a=R$ follows from
$zF'/F=z(P'Q-PQ')/(PQ)$.
If $\kappa_1,\ldots,\kappa_D$ were all zero, the coefficients
through degree $D$ of $(PQ)\sum_{a\ge1}\kappa_az^a$ would vanish,
contradicting $R\ne0$ and $\deg R\le D$. Coefficient comparison gives
\begin{equation}\label{eq:rational-recurrence}
 \exists s\in[D]:\kappa_s\ne0,\qquad
 h_0\kappa_n+\cdots+h_D\kappa_{n-D}=0\quad(n>D).
\end{equation}
Choose a fixed prime $\ell\nmid h_0h_D\kappa_s$.
Modulo $\ell$, the recurrence updates
$(\kappa_1,\ldots,\kappa_D)$ by an invertible map: the nonzero
trailing coefficient $-h_D/h_0$ lets us recover the preceding
coordinate. Every update uses $n>D$ in
\eqref{eq:rational-recurrence}. Invertibility makes the finite orbit
a cycle through the nonzero initial state, of length
$M\le\ell^D-1$. Hence
\[
 \kappa_{s+Mt}\equiv\kappa_s\ne0\pmod\ell\qquad(t\ge0).
\]
Searching for $\ell$ and iterating until the initial state recurs
determines $M,s$. This search depends only on the fixed rule $F$;
the resulting $\ell,D,M,s$ are constants in the reduction. The oracle
primes $p_j$ in \eqref{eq:good-primes} are selected separately for
each source instance.
\end{proof}

\begin{proof}[Proof of Theorem~\ref{thm:main}]
For $F\ne1$, Lemmas~\ref{lem:rational-effective} and
\ref{lem:rational-period} verify the hypotheses of
Theorem~\ref{thm:criterion}. For $F=1$, every cell is zero, so
\[
 Z_1(\mathbf r,\mathbf c)=
 \begin{cases}1,&\mathbf r=0,\ \mathbf c=0,\\0,&\text{otherwise}.
 \end{cases}\qedhere
\]
\end{proof}

\Needspace{9\baselineskip}
\section*{AI methodology statement}
We used OpenAI's GPT-5.6~Sol to review the literature, explore proof strategies,
and draft the paper. In particular, we worked with it on the replication
congruence (Theorem~\ref{thm:replication}) and the nonvanishing argument
for rational rules (Lemma~\ref{lem:rational-period}). With assistance from
OpenAI's GPT-6~Astra, we revised the prose and clarified the proofs.
We formulated the research question independently, checked and finalized
all claims and proofs, and take full responsibility for the paper.
The~\href{https://github.com/liuchliuch/margin-counting-lean}{\leanIcon\,Lean~formalization}
is available on GitHub.

\clearpage
\appendix
\section{Rational weights, entry sets, and Euler products}\label{app:extensions}
\subsection{Rational weights}
\begin{remark}\label{rem:rational-weights}
Let $F\in\Q(z)\cap\Q_{\ge0}[[z]]$ be fixed with $F(0)=1$.
In this remark, an exact rational answer is encoded by its coprime
numerator and positive denominator in binary; the oracle reduction
convention extends to this encoding.
There is a fixed positive integer $D$ such that
$G(z)=F(Dz)\in\Z_{\ge0}[[z]]$. Indeed, write $F=P/Q$ with
$P,Q\in\Z[z]$ and $P(0)=Q(0)=c\ne0$, and take $D=|c|$.
Both $P(Dz)/c$ and $Q(Dz)/c$ have integer coefficients and constant
term one. The latter has an inverse in $\Z[[z]]$, so their quotient
$G$ has integer coefficients. They are nonnegative because
$[z^t]G(z)=D^t w_t\ge0$, and $G(0)=1$.

Every matrix with margins of common total $N$ receives the same
additional factor $D^N$. Consequently,
\[
 Z_G(\mathbf r,\mathbf c)=D^N Z_F(\mathbf r,\mathbf c).
\]
Since $D$ is fixed, $D^N$ has $O(N+1)$ bits, and the two exact
evaluations reduce to each other by polynomial-time multiplication
or division for unary margins. Theorem~\ref{thm:main} therefore
gives a polynomial-time algorithm when $F=1$ and $\shP$-hardness
otherwise, preserving the column-regular restriction and the
nonadaptive reductions. For $F\ne1$, the integer-valued function
$D^N Z_F=Z_G$ is $\shP$-complete; the rational-valued function
$Z_F$ itself need not belong to $\shP$.
\end{remark}

\subsection{Entry sets}
An entry alphabet is a fixed set
$S\subseteq\NN$; its unweighted rule, when $0\in S$, is
$F_S(z)=\sum_{t\in S}z^t$.
For any fixed alphabet $S$, write $Z_S(\mathbf r,\mathbf c)$ for
the unweighted count of matrices whose entries belong to $S$.
The set $S$ is ultimately periodic if
\[
 \exists A\in\NN,\ D\in\N\quad
 \forall t\in\NN,\ t\ge A:\quad (t\in S\Longleftrightarrow t+D\in S).
\]
Finite sets are included in this definition.

\begin{corollary}\label{cor:alphabets}
Let $S\subseteq\NN$ be fixed and ultimately periodic, and let $Z_S$
count matrices with entries in $S$ and explicit unary margins. Then
\[
 |S|\le1\Longrightarrow Z_S\in\FP,\qquad
 |S|\ge2\Longrightarrow Z_S\text{ is }\shP\text{-complete}.
\]
The column-regular restriction of Theorem~\ref{thm:main} is preserved.
\end{corollary}
\begin{proof}
First suppose $0\in S$. For an eventual period $D$ and threshold $A$,
the series $F_S$ is a polynomial plus finitely many terms
$z^b/(1-z^D)$, one for each permitted residue class in the tail.
Thus $F_S\in\Q(z)\cap\Z_{\ge0}[[z]]$, $F_S(0)=1$, and
$|S|\ge2\Rightarrow F_S\ne1$. Apply Theorem~\ref{thm:main}.

If $s_0=\min S>0$, put $S'=\{t-s_0:t\in S\}$.
The set $S'$ is ultimately periodic and contains zero. Entrywise
translation is a bijection
\begin{equation}\label{eq:alphabet-shift}
 Z_{S'}(\mathbf r,\mathbf c)
 =Z_S(\mathbf r+s_0n\one_m,\mathbf c+s_0m\one_n).
\end{equation}
The added total satisfies $s_0mn\le s_0(m+n)^2/4$, polynomial
in the explicit input length.
The column-regular restriction is preserved. Membership in
$\shP$ follows from a bounded-value matrix certificate and the fixed
periodic membership test for $S$. A singleton permits at most one
matrix; the empty alphabet permits none for positive dimensions.
\end{proof}

Every fixed finite alphabet satisfies Corollary~\ref{cor:alphabets}.
For nonempty finite $S$, with $D_* =\max S$, feasible margins satisfy
$r_i\le nD_*$ and $c_j\le mD_*$. Thus rejecting larger margins and
expanding the remaining margins gives polynomial equivalence of
binary and unary encodings. No such equivalence is asserted for an
infinite alphabet.

\subsection{Euler products}
Some local rules illustrate the coefficient controlling replication:
\begin{equation}\label{eq:examples}
\begin{array}{c|c}
 F(z)&\kappa_a\\\hline
 1+z&(-1)^{a-1}\\
 (1-z)^{-1}&1\\
 1+z+\cdots+z^D&1-(D+1)\mathbf1_{D+1\mid a}\\
 (1+z)^b&b(-1)^{a-1}\\
 (1-z)^{-b}&b\\
 (1+z)/(1-z)&2\mathbf1_{a\text{ odd}}
\end{array}
\end{equation}
Here $D,b\ge1$, and $\mathbf1_E$ equals one when $E$ holds and zero
otherwise. For the last rule, the affine map $a_i'=2a_i+1$ avoids
all zero logarithmic coefficients. Hence universal nonvanishing of
every $\kappa_a$ is unnecessary.

\begin{theorem}\label{thm:euler}
Let $(b_j)_{j\ge1}$ be a fixed sequence in $\NN$, not identically
zero, such that $b_j$ is computable in $\poly(j+1)$ bit operations.
For
\begin{equation}\label{eq:euler}
 F(z)=\prod_{j\ge1}(1-z^j)^{-b_j},
\end{equation}
$Z_F$ is $\shP$-complete for unary margins, including the
column-regular restriction.
\end{theorem}
\begin{proof}
Only factors with $j\le N$ affect coefficients through degree $N$.
For $b_j>0$,
\[
 [z^{jt}](1-z^j)^{-b_j}=\binom{b_j+t-1}{t}.
\]
For $0\le t\le\lfloor N/j\rfloor$, compute these coefficients by
$c_0=1$ and $c_t=c_{t-1}(b_j+t-1)/t$, then multiply the factors
truncated at degree $N$. This takes polynomial time once bit lengths
are bounded, even when the numerical value of $b_j$ is large. Put
$R_N=\sum_{j=1}^N b_j$. A coloured partition of total at most $N$
is encoded injectively by its sorted list of at most $N$ coloured
parts. There are at most $R_N$ part types of size at most $N$, so
\[
 w_N\le (N+1)\max(1,R_N)^N,\qquad\bits(w_N)=\poly(N+1).
\]
Thus $F$ is effective. Formal logarithmic differentiation gives
\[
 \frac{zF'}F
 =\sum_{j\ge1}\frac{j b_jz^j}{1-z^j},\qquad
 \kappa_a=\sum_{\substack{j\ge1\\j\mid a}}j b_j.
\]
Choose a fixed $j_0$ with $b_{j_0}>0$. Then
$\kappa_{j_0t}\ge j_0b_{j_0}>0$ for every $t\ge1$.
Theorem~\ref{thm:criterion} applies with $M=j_0$, $s=0$.
\end{proof}

For $b_j=1$, $w_t$ is the ordinary integer partition number and
$\kappa_a=\sum_{j\mid a}j$. Theorem~\ref{thm:euler} therefore gives
nonrational rules as well as rational ones. It is a sufficient
extension, not a classification of all effective formal series.

\section{Prescribed-degree graphs and finite symmetric alphabets}\label{sec:graphs}
An $m\times n$ table specifies the edges between two labelled
vertex sets. To recover exactly these tables from a degree list,
we force all internal edges in one set to their largest allowed
value, and all internal edges in the other set to their smallest.
Subtracting the degree totals cancels the edges between the sets;
equality in the two internal bounds forces both blocks separately.

A labelled loopless graph with edge alphabet $S\subseteq\NN$ is an
assignment $e_{uv}\in S$ to each $\{u,v\}\subseteq[v_0]$,
$u\ne v$. Its degree is $d_u=\sum_{v\in[v_0]\setminus\{u\}}e_{uv}$.
A clique is a vertex set whose
pairs are all edges; an independent set has no internal edges. A split
graph admits a partition into a clique and an independent set.
For symmetric matrices with diagonal entries allowed, each diagonal
entry contributes once to its row sum.

\begin{theorem}\label{thm:graphs}
Let $S\subseteq\NN$ be fixed and finite, with $|S|\ge2$.
Counting labelled loopless edge-valued graphs with values in $S$ and
prescribed unary degrees is $\shP$-complete. The same holds for
symmetric matrices over $S$ with prescribed unary row sums, when
diagonal entries are allowed and counted once.
\end{theorem}
\begin{proof}
Put $s=\min S$, $b=\max S$. Given an $m\times n$ $S$-table instance
$(\mathbf r,\mathbf c)$ with valid margins, partition $m+n$ labelled vertices as
$U=[m]$ and $V=\{m+1,\ldots,m+n\}$. Prescribe degrees
\begin{equation}\label{eq:graph-map}
 \mathbf d=(b(m-1)\one_m+\mathbf r,
            s(n-1)\one_n+\mathbf c).
\end{equation}
For any realization, let $e(U)$ and $e(V)$ be the sums of the
unordered internal edge values. Equal table totals imply
\begin{align*}
 \sum_{u\in U}d_u-\sum_{v\in V}d_v
 &=bm(m-1)-sn(n-1)=2e(U)-2e(V),\\
 e(U)&\le b\binom m2,\qquad e(V)\ge s\binom n2.
\end{align*}
Indeed, the nonnegative deficits satisfy
\[
 \left(b\binom m2-e(U)\right)
 +\left(e(V)-s\binom n2\right)=0.
\]
Each deficit is a sum of nonnegative edgewise deficits; their sum
being zero forces every summand to vanish. Thus
\[
 e_{uu'}=b\quad(u\ne u'\in U),\qquad
 e_{vv'}=s\quad(v\ne v'\in V).
\]
The remaining values $A_{ij}=e_{i,m+j}$ form exactly an $S$-table
with margins $(\mathbf r,\mathbf c)$. Conversely every such table
extends uniquely.

For symmetric matrices with diagonal counted once, use
\begin{equation}\label{eq:symmetric-map}
 \mathbf d=(bm\one_m+\mathbf r,
            sn\one_n+\mathbf c).
\end{equation}
For a symmetric realization $A=(a_{uv})_{u,v\in U\cup V}$,
write $A_{U,U}$ and $A_{V,V}$ for its restrictions to the indicated
row and column sets. Let $I_U=\sum_{u,u'\in U}a_{uu'}$ and
$I_V=\sum_{v,v'\in V}a_{vv'}$, so off-diagonal internal entries
occur twice and diagonal entries once. Then
\[
 \sum_{u\in U}d_u-\sum_{v\in V}d_v=bm^2-sn^2=I_U-I_V,
 \qquad I_U\le bm^2,\quad I_V\ge sn^2.
\]
Hence $A_{U,U}=b\one_m\one_m^{\mathsf T}$ and
$A_{V,V}=s\one_n\one_n^{\mathsf T}$, and the cross block is again
in bijection with the original table.

The added unary totals are $O(b(m+n)^2)$; $b$ is fixed.
Guessing one allowed value for each unordered pair, and also each
diagonal position when present, proves membership in $\shP$.
Corollary~\ref{cor:alphabets} in Appendix~\ref{app:extensions} proves
hardness under the stated nonadaptive Turing convention.
\end{proof}

For $S=\{0,1\}$, the degrees in \eqref{eq:graph-map} force $U$ to be
a clique and $V$ to be an independent set. Thus every realization
is a split graph \cite{HammerSimeone}. For $|S|\le1$, at most one
graph or matrix can realize a given list, giving the corresponding
polynomial-time cases.

There is also a weighted consequence for polynomial local rules.
Attach a colour once to each independent unordered edge, rather than
to both ordered entries of a symmetric matrix. If $F$ is a fixed
nonconstant polynomial local rule of degree $b$, construction
\eqref{eq:graph-map} with $s=0$ multiplies $Z_F$ by
$w_b^{\binom m2}$; construction \eqref{eq:symmetric-map} multiplies
it by $w_b^{m(m+1)/2}$. These known positive factors have polynomial
bit length and can be divided out exactly.

\section{Unary Kostka and Littlewood--Richardson coefficients}\label{sec:algebra}
The RSK correspondence replaces a matrix
by two tableaux of a common variable shape. A single Kostka number,
however, prescribes one fixed shape. The column-complementation
bijection below fills the unused part of a rectangle with the
information in the second tableau. A disjoint-row construction then
expresses that Kostka number as one Littlewood--Richardson coefficient.
Both transformations preserve counts exactly.

\subsection{Tableaux and RSK}\label{subsec:tableaux}
A partition is a finite nonincreasing list
$\lambda=(\lambda_1\ge\cdots\ge\lambda_s>0)$; zero parts may be
appended, and the empty partition $\varnothing$ of size zero is allowed. Its size is $|\lambda|=\sum_{i=1}^s\lambda_i$, its Young diagram is
$\{(i,j):1\le i\le s,\ 1\le j\le\lambda_i\}$, with rows
numbered downwards and columns rightwards, and its conjugate has parts
$\lambda'_j=\#\{i\in[s]:\lambda_i\ge j\}$ for $j\ge1$.
Write $\lambda\vdash L$ when $|\lambda|=L$.
For partitions $\lambda,\mu$, write $\mu\subseteq\lambda$ when
$\mu_i\le\lambda_i$ for every $i$. In this case the skew Young
diagram $\lambda/\mu$ is obtained by removing the diagram of the
inner partition $\mu$ from that of the outer partition $\lambda$.
The rectangle $(N^m)$ has $m$ rows of length $N$.
A weak composition $\beta\in\NN^s$ is an ordered list with no
monotonicity requirement.

A semistandard Young tableau (SSYT) of a Young diagram or a skew
Young diagram is a filling by positive integers, weakly increasing
along rows from left to right and strictly increasing down columns.
Let $\SSYT(\lambda/\mu)$ denote the set of such fillings of
$\lambda/\mu$. For $P\in\SSYT(\lambda/\mu)$, its shape is
$\shape(P)=\lambda/\mu$, and its content $\wt(P)=\beta$ has
$\beta_i$ entries equal to $i$; all entries outside the listed
alphabet have count zero. When $\mu=\varnothing$, we write
$\SSYT(\lambda)=\SSYT(\lambda/\varnothing)$ and
$\shape(P)=\lambda$. For a partition $\lambda$ and a content
vector $\beta$, the Kostka number is
\[
 K_{\lambda,\beta}
 =\#\{P\in\SSYT(\lambda):\wt(P)=\beta\}.
\]
The Robinson--Schensted--Knuth correspondence (RSK) is a bijection
between nonnegative integer matrices and pairs of SSYT with a
common Young diagram \cite[Theorem 2]{Knuth}:
\begin{equation}\label{eq:RSK}
 \begin{aligned}
 A\in\NN^{m\times n}&\longleftrightarrow(P,Q),\\
 \shape(P)&=\shape(Q)=\lambda,\\
 \wt(P)&=A^{\mathsf T}\one_m,\qquad \wt(Q)=A\one_n.
 \end{aligned}
\end{equation}
The entries of $P$ lie in $[n]$ and those of $Q$ in $[m]$.
Thus column and row totals become the respective tableau contents.

To construct $(P,Q)$ from $A$, list each pair of row and column
indices $(i,j)$ exactly $A_{ij}$ times, ordered by increasing $i$
and, for each fixed $i$, by increasing $j$. Start with two empty
tableaux $P,Q$ and process the pairs in this order. For each pair
$(i,j)$, insert $j$ starting in the first row of $P$. To insert a
number $x$ into a row, compare it with that row's entries from left
to right. If $x$ is at least every entry, append $x$ at the end of
the row and stop; this also applies to an empty row. Otherwise,
replace only the leftmost entry $y>x$ by $x$, and insert the
displaced number $y$ into the next row by repeating the comparison
from the left. Its position is determined afresh in each row.
Each pair creates exactly one new cell; a new row appears only
if insertion reaches beyond the existing rows. Add a cell at the
same position in $Q$ and fill it with $i$, leaving all previous
entries of $Q$ unchanged.

For example, the matrix below gives the indicated ordered list:
\[
 A=\begin{pmatrix}0&0&0&2\\1&0&1&0\\0&1&0&0\end{pmatrix}
 \quad\longmapsto\quad (1,4),\ (1,4),\ (2,1),\ (2,3),\ (3,2).
\]
The successive pairs produce the following tableaux, read from
left to right:
\[
\begin{array}{c@{\qquad}c@{\qquad}c@{\qquad}c@{\qquad}c@{\qquad}c}
 \text{step}&1&2&3&4&5\\
 \text{pair processed}&(1,4)&(1,4)&(2,1)&(2,3)&(3,2)\\[4pt]
 P&
 \begin{array}{|c|}\hline 4\\\hline\end{array}&
 \begin{array}{|c|c|}\hline 4&4\\\hline\end{array}&
 \begin{array}{|c|c|}\hline 1&4\\\hline
 4&\multicolumn{1}{c}{}\\\cline{1-1}\end{array}&
 \begin{array}{|c|c|}\hline 1&3\\\hline 4&4\\\hline\end{array}&
 \begin{array}{|c|c|}\hline 1&2\\\hline
 3&4\\\hline 4&\multicolumn{1}{c}{}\\\cline{1-1}\end{array}\\[24pt]
 Q&
 \begin{array}{|c|}\hline 1\\\hline\end{array}&
 \begin{array}{|c|c|}\hline 1&1\\\hline\end{array}&
 \begin{array}{|c|c|}\hline 1&1\\\hline
 2&\multicolumn{1}{c}{}\\\cline{1-1}\end{array}&
 \begin{array}{|c|c|}\hline 1&1\\\hline 2&2\\\hline\end{array}&
 \begin{array}{|c|c|}\hline 1&1\\\hline
 2&2\\\hline 3&\multicolumn{1}{c}{}\\\cline{1-1}\end{array}
\end{array}
\]
In step~2, the inserted $4$ equals the existing $4$, so it is
appended to the first row. In step~5, inserting $2$ replaces the
$3$ in the second column of the first row. That $3$ is then compared
with the second row $(4,4)$: it replaces the $4$ in the first
column, and the displaced $4$ enters a new third row. The insertion
therefore changes columns as it proceeds downwards. The new cell
is at position $(3,1)$, so $Q$ receives $i=3$ there. Both final
tableaux have shape $(2,2,1)$; their contents are
$\wt(P)=(1,1,1,2)$ and $\wt(Q)=(2,2,1)$, the column and row sums of $A$.

\subsection{Rectangular tableaux}
\begin{lemma}\label{lem:complement}
Let $L,m\ge1$, $R=(L^m)$, and $\lambda\subseteq R$, padded
to $m$ parts. Fix $\gamma\in\{0,\ldots,L\}^m$. Put
$\lambda^c=(L-\lambda_m,\ldots,L-\lambda_1)$.
For $Q\in\SSYT(\lambda)$ with entries in $[m]$ and $j\in[L]$,
let $C_j\subseteq[m]$ be the set of entries in column $j$,
taking $C_j=\varnothing$ for
missing columns through $L$. Define $Q^c$ by putting
$[m]\setminus C_{L+1-j}$ in increasing order in column $j$.
Then $Q\mapsto Q^c$ is an involutive bijection
\begin{equation}\label{eq:complement-bijection}
 \{Q\in\SSYT(\lambda):\wt(Q)=\gamma,\ \text{entries}\le m\}
 \longleftrightarrow
 \{Q^c\in\SSYT(\lambda^c):\wt(Q^c)=L\one_m-\gamma\}.
\end{equation}
Rotating $Q^c$ by $180$ degrees inside $R$ and replacing every letter
$i$ by $m+1-i$ gives a skew SSYT on $R/\lambda$ of content
$(L-\gamma_m,\ldots,L-\gamma_1)$.
\end{lemma}
\begin{proof}
For the column sets in the statement, column $j$ of $Q^c$ has
entries $[m]\setminus C_{L+1-j}$.
Its length is $m-\lambda'_{L+1-j}=(\lambda^c)'_j$.
For adjacent original columns $C_j,C_{j+1}$, arrange each in
increasing order. The left entries are componentwise at most the
right entries exactly when the left column has at least as many
entries at or below each threshold. Thus the row inequalities are
equivalent to
\begin{equation}\label{eq:prefix-columns}
 |C_j\cap[u]|\ge|C_{j+1}\cap[u]|\qquad(u\in[m]).
\end{equation}
Complementation reverses \eqref{eq:prefix-columns}; reversing column
order restores it. Columns of $Q^c$ are strict by construction.
Each letter occurs exactly $L$ times in the original and complement
columns together, giving $\wt(Q^c)=L\one_m-\gamma$.
Applying the column operation twice is the identity. Finally,
rotation sends $\lambda^c$ to $R/\lambda$, and rotation together
with letter reversal preserves both tableau inequalities.
\end{proof}

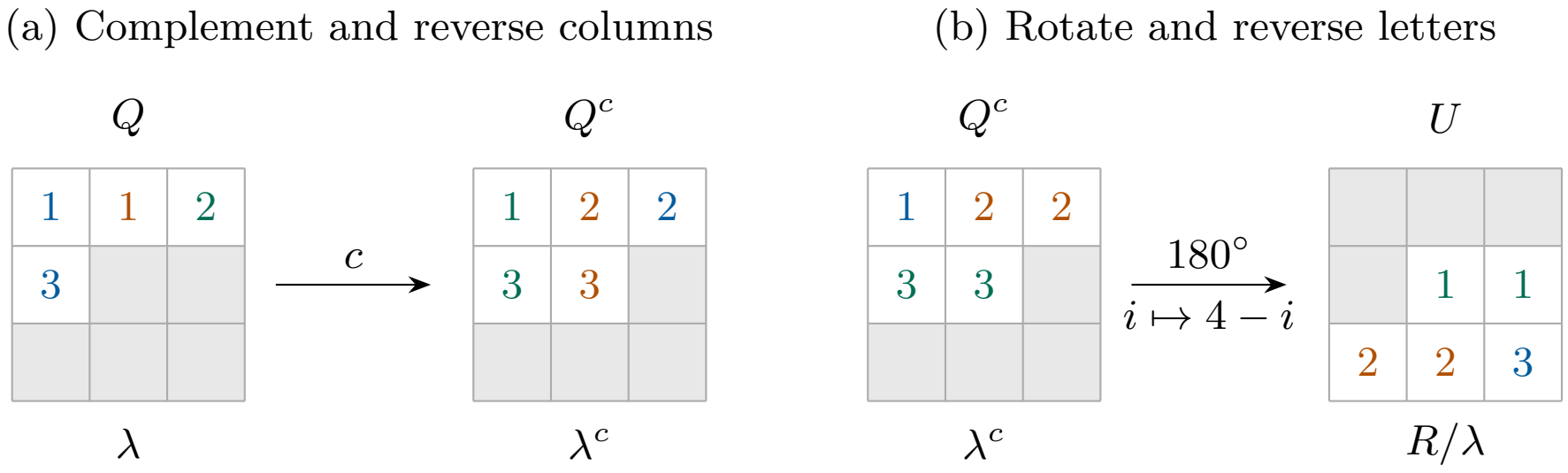
\begin{figure}[htbp]
\centering
\definecolor{complementblue}{RGB}{0,92,158}
\definecolor{complementorange}{RGB}{177,79,0}
\definecolor{complementgreen}{RGB}{0,110,84}
\begin{tikzpicture}[x=0.58cm,y=-0.58cm,>=Stealth,
 every node/.style={font=\small},
 matchone/.style={text=complementblue},
 matchtwo/.style={text=complementorange},
 matchthree/.style={text=complementgreen}]
 \node at (4.475,-1.8) {(a) Complement and reverse columns};
 \begin{scope}
  \fill[gray!18] (0,0) rectangle (3,3);
  \fill[white] (0,0) rectangle (3,1);
  \fill[white] (0,1) rectangle (1,2);
  \foreach \j in {0,...,3}{\draw[gray!65] (\j,0)--(\j,3); \draw[gray!65] (0,\j)--(3,\j);}
  \node[matchone] at (.5,.5) {$1$};
  \node[matchtwo] at (1.5,.5) {$1$};
  \node[matchthree] at (2.5,.5) {$2$};
  \node[matchone] at (.5,1.5) {$3$};
  \node at (1.5,-.65) {$Q$};
  \node at (1.5,3.55) {$\lambda$};
 \end{scope}
 \draw[->] (3.4,1.5)--(5.4,1.5) node[midway,above] {$c$};
 \begin{scope}[xshift=3.45cm]
  \fill[gray!18] (0,0) rectangle (3,3);
  \fill[white] (0,0) rectangle (3,1);
  \fill[white] (0,1) rectangle (2,2);
  \foreach \j in {0,...,3}{\draw[gray!65] (\j,0)--(\j,3); \draw[gray!65] (0,\j)--(3,\j);}
  \node[matchthree] at (.5,.5) {$1$};
  \node[matchtwo] at (1.5,.5) {$2$};
  \node[matchone] at (2.5,.5) {$2$};
  \node[matchthree] at (.5,1.5) {$3$};
  \node[matchtwo] at (1.5,1.5) {$3$};
  \node at (1.5,-.65) {$Q^c$};
  \node at (1.5,3.55) {$\lambda^c$};
 \end{scope}
 \begin{scope}[xshift=6.4cm]
  \node at (4.475,-1.8) {(b) Rotate and reverse letters};
  \begin{scope}
   \fill[gray!18] (0,0) rectangle (3,3);
   \fill[white] (0,0) rectangle (3,1);
   \fill[white] (0,1) rectangle (2,2);
   \foreach \j in {0,...,3}{\draw[gray!65] (\j,0)--(\j,3); \draw[gray!65] (0,\j)--(3,\j);}
   \node[matchone] at (.5,.5) {$1$};
   \node[matchtwo] at (1.5,.5) {$2$};
   \node[matchtwo] at (2.5,.5) {$2$};
   \node[matchthree] at (.5,1.5) {$3$};
   \node[matchthree] at (1.5,1.5) {$3$};
   \node at (1.5,-.65) {$Q^c$};
   \node at (1.5,3.55) {$\lambda^c$};
  \end{scope}
  \draw[->] (3.4,1.5)--(5.4,1.5)
       node[midway,above] {$180^\circ$}
       node[midway,below] {$i\mapsto4-i$};
  \begin{scope}[xshift=3.45cm]
   \fill[white] (0,0) rectangle (3,3);
   \fill[gray!18] (0,0) rectangle (3,1);
   \fill[gray!18] (0,1) rectangle (1,2);
   \foreach \j in {0,...,3}{\draw[gray!65] (\j,0)--(\j,3); \draw[gray!65] (0,\j)--(3,\j);}
   \node[matchthree] at (1.5,1.5) {$1$};
   \node[matchthree] at (2.5,1.5) {$1$};
   \node[matchtwo] at (.5,2.5) {$2$};
   \node[matchtwo] at (1.5,2.5) {$2$};
   \node[matchone] at (2.5,2.5) {$3$};
   \node at (1.5,-.65) {$U$};
   \node at (1.5,3.55) {$R/\lambda$};
  \end{scope}
 \end{scope}
\end{tikzpicture}
\caption{Column complementation for $R=(3^3)$ and
$\lambda=(3,1)$. (a) Take column complements in $[3]$ and reverse
column order; matching colours identify corresponding columns.
(b) Rotate by $180$ degrees and replace $i$ by $4-i$; matching
colours identify corresponding letters. Grey cells lie outside the
displayed tableau shape. The resulting tableau $U$ occupies $R/\lambda$.}
\label{fig:complement}
\end{figure}

Figure~\ref{fig:complement} illustrates the two operations in
Lemma~\ref{lem:complement}. Reversing the column order restores the
row inequalities after taking complements; rotation with letter
reversal then places the tableau in the skew complement of its
original shape.

\begin{proposition}\label{prop:Kostka}
For a valid $m\times n$ table instance of total $N>0$, set
\begin{equation}\label{eq:Kostka-parameters}
 R=(N^m),\qquad
 \beta=(c_1,\ldots,c_n,N-r_1,\ldots,N-r_m).
\end{equation}
Here $\beta$ is a content vector, with no ordering requirement
(Appendix~\ref{subsec:tableaux}). Then
\begin{equation}\label{eq:Kostka-equality}
 \CT(\mathbf r,\mathbf c)=K_{R,\beta},\qquad
 |R|=|\beta|=mN.
\end{equation}
\end{proposition}
\begin{proof}
Reverse the rows of $A$ to compensate for the content reversal in
Lemma~\ref{lem:complement}, and apply \eqref{eq:RSK}, obtaining
\[
 \shape(P)=\shape(Q)=\lambda,\quad |\lambda|=N,
 \quad\wt(P)=\mathbf c,\quad\wt(Q)=(r_m,\ldots,r_1).
\]
The alphabet of $Q$ is $[m]$, so $\lambda$ has at most $m$ rows;
$|\lambda|=N$ implies $\lambda_1\le N$. Thus $\lambda\subseteq R$.
Lemma~\ref{lem:complement}, with rotation and letter reversal, sends
$Q$ to a skew tableau $U$ on $R/\lambda$ with
$\wt(U)=(N-r_1,\ldots,N-r_m)$.
Define a filling $W$ of $R$ by
\[
 W(i,j)=
 \begin{cases}
 P(i,j),&(i,j)\in\lambda,\\
 n+U(i,j),&(i,j)\in R/\lambda.
 \end{cases}
\]
Both regions are semistandard. Since $\lambda$ is a Young subdiagram,
crossing the boundary to the right or down always passes from $P$
to $n+U$, whose letters are strictly larger. Hence $W\in\SSYT(R)$ and $\wt(W)=\beta$.

Conversely, the row and column inequalities make the cells of $W$
with entries at most $n$ closed under moving left or up. They form
a Young subdiagram $\lambda$ of size $\sum_{j=1}^n c_j=N$.
Restriction gives $P$;
subtracting $n$ on the complement gives $U$. Invert
Lemma~\ref{lem:complement}, invert RSK, and reverse the rows.
The recovered matrix has margins $(\mathbf r,\mathbf c)$, proving
the bijection. Its output has $mN$ cells and $m+n$ content entries.
\end{proof}

\subsection{LR coefficients}\label{subsec:schur}
The Littlewood--Richardson coefficients $c^\nu_{\sigma,\lambda}$
are the structure constants for multiplication of Schur functions
\cite[Chapter I, Section 9]{Macdonald}. A standard realisation of
Kostka numbers as Littlewood--Richardson coefficients
\cite{StanleyKostkaLR} transfers the preceding counting result to
these coefficients. For $\beta\in\NN^d$ and
$\lambda\vdash|\beta|$, set
\[
 \sigma_i=\sum_{j=i+1}^d\beta_j,\qquad
 \nu_i=\sum_{j=i}^d\beta_j\qquad(i\in[d]).
\]
Then $\sigma\subseteq\nu$ are partitions, and the standard identity gives
\begin{equation}\label{eq:LR-equality}
 K_{\lambda,\beta}=c^\nu_{\sigma,\lambda},\qquad
 |\nu|=\sum_{j=1}^d j\beta_j\le d|\beta|.
\end{equation}
Thus the conversion preserves the count and has polynomial unary
size. Moreover, $\lambda$ is unchanged and the rows of $\nu/\sigma$
have pairwise disjoint column intervals, since $\nu_{i+1}=\sigma_i$
for $1\le i<d$.

\begin{corollary}\label{cor:algebra}
Computing unary Kostka numbers is $\shP$-complete even when the shape
is a rectangle. Computing unary Littlewood--Richardson coefficients
is $\shP$-complete even when one lower partition is a rectangle and
the skew diagram specified by the other lower partition and the upper
partition has pairwise disjoint row-column intervals.
\end{corollary}
\begin{proof}
Combine Corollary~\ref{cor:basic} with
Proposition~\ref{prop:Kostka} and \eqref{eq:LR-equality}:
\[
 \CT(\mathbf r,\mathbf c)=K_{R,\beta}=c^\nu_{\sigma,R},\qquad
 |R|=|\beta|=mN,\qquad |\nu|\le(m+n)mN.
\]
All output lists have polynomial unary size. If the Kostka input
convention requires a partition, sorting $\beta$ preserves the count
by symmetry of the Schur function \cite[Chapter I, Section 5]{Macdonald}.
Both counting problems belong to $\shP$ for unary inputs by their
tableau rules \cite[Section 3]{Narayanan}.
\end{proof}

\section{Replication for fixed-dimensional arrays}\label{sec:higher}
Setting the extra axis lengths to one embeds matrix counting in
every dimension. We extend the replication identity of
Theorem~\ref{thm:replication} to obtain hardness even when the first
$d-1$ margin vectors coincide and the last is constant. The residue
again recovers the whole-weight assignment count
$T(\mathbf a,\mathbf b)$ defined in \eqref{eq:assignment}.

For $d\ge2$ and positive sizes $n_1,\ldots,n_d$, a nonnegative
integer $d$-array is a function $A:\mathcal I\to\NN$ on the index
set $\mathcal I=\prod_{s=1}^d[n_s]$, with entries $A_I$ at positions
$I=(i_1,\ldots,i_d)\in\mathcal I$. For $s\in[d]$, its one-coordinate
margin in direction $s$ is
\begin{equation}\label{eq:axial-definition}
 r^{(s)}_j=\sum_{\substack{I\in\mathcal I\\i_s=j}}A_I\qquad(j\in[n_s]).
\end{equation}
Thus $\sum_{j=1}^{n_s}r^{(s)}_j=N$ is independent of $s$.
For prescribed vectors $\mathbf r^{(s)}\in\NN^{n_s}$ of common
total $N$, let $Z_F^{(d)}(\mathbf r^{(1)},\ldots,\mathbf r^{(d)})$
be the sum of $\prod_{I\in\mathcal I}w_{A_I}$ over arrays with
these margins. As for matrices, the integer weights count independent
cell colours. The superscript $(s)$ labels a coordinate direction;
$(d)$ specifies the dimension. We call \eqref{eq:axial-definition}
one-coordinate margins (also one-dimensional axial margins).
In dimension three these are sums over two-dimensional slices.
Fixing $d-1$ coordinates instead gives line sums. Dimension $d$
is fixed in every complexity statement below. With the list separators
of Section~\ref{subsec:encoding}, the unary input length is
$\Theta(\sum_{s=1}^d n_s+dN)$.

Fix $d\ge2$, write $h=d-1$, and let
$\mathbf a\in\N^k$, $\mathbf b\in\N^q$ have equal totals.
Assume $a_1,\ldots,a_k$ are pairwise distinct. For a prime
$p>\max(a_1,\ldots,a_k,b_1,\ldots,b_q)$, define
\[
 Z_{p,d}=Z_F^{(d)}(
 \underbrace{\rep{\mathbf a}{p},\ldots,\rep{\mathbf a}{p}}_{h},
 \rep{\mathbf b}{p}).
\]

\begin{theorem}\label{thm:higher}
For every local rule $F$,
\begin{equation}\label{eq:higher-congruence}
 \boxed{p^{hk}\mid Z_{p,d},\qquad
 \frac{Z_{p,d}}{p^{hk}}
 \equiv(-1)^{hk}T(\mathbf a,\mathbf b)
                 \prod_{i=1}^k\frac{\kappa_{a_i}}{a_i}\pmod p.}
\end{equation}
\end{theorem}
\begin{proof}
We first obtain the integer quotient from a free translation action.
The remaining fixed orbits are described by block weights; modulo $p$,
only terms with $k$ nonzero blocks can survive, each carrying one
whole source weight.
Let $\Omega$ be the set of coloured arrays counted by $Z_{p,d}$.
In dimension three, a position has coordinates
$((i_1,u_1),(i_2,u_2),(j,v))$: the group labels $(i_1,i_2,j)$
select a block, and the copy labels $(u_1,u_2,v)$ select a cell
within it. In general, index the blocks by
$\mathcal J=[k]^h\times[q]$ and write
\[
 I=(i_1,\ldots,i_h,j)\in\mathcal J,\quad
 (\mathbf u,v)=(u_1,\ldots,u_h,v)\in\F_p^{h+1}.
\]
A position is specified by $(I;\mathbf u,v)$. A block $I$ fixes
the $h+1$ group labels and contains the
$p^{h+1}$ positions indexed by $(\mathbf u,v)$. Write
$A^I(\mathbf u,v)$ for the coloured entry in block $I$ at that
position. For $s\in[h]$, fixing the full coordinate $(i_s,u_s)$
gives a slice of sum $a_{i_s}$; fixing $(j,v)$ gives a slice of
sum $b_j$. Call a block active if it contains a positive entry.

\emph{Free action.}
Let $R=(\F_p)^{hk}$, $C=(\F_p)^q$, indexing the coordinates of $R$
by $(s,i)\in[h]\times[k]$ and those of $C$ by $j\in[q]$.
For $A\in\Omega$, $\alpha\in R$, and $\beta\in C$,
define commuting actions on $\Omega$ by
\begin{align*}
 (\tau_\alpha A)^I(\mathbf u,v)
 &=A^I(u_1-\alpha_{1,i_1},\ldots,u_h-\alpha_{h,i_h},v),\\
 (\sigma_\beta A)^I(\mathbf u,v)&=A^I(\mathbf u,v-\beta_j).
\end{align*}
Both actions preserve every numerical margin. If
$\tau_\alpha A=A$ with $\alpha\ne0$, choose $(s,i)$ with
$\alpha_{s,i}\ne0$. The margin $a_i>0$ supplies a positive cell
incident with this coordinate group. Its orbit under $\tau_\alpha$
has $p$ distinct positive cells with the same full last coordinate
$(j,v)$. That single margin is at least $p$, contradicting $b_j<p$.
Therefore $R$ acts freely. Since the actions commute, $C$ acts on
$\mathcal Q=\Omega/R$ by $\beta(RA)=R(\sigma_\beta A)$.
Its fixed orbit set is
\[
 \mathcal Q^C=\{O\in\mathcal Q:\beta O=O\text{ for all }\beta\in C\}.
\]
Applying \eqref{eq:orbit-congruence} to this induced action gives
\begin{equation}\label{eq:higher-quotient}
 |\mathcal Q|=Z_{p,d}/p^{hk}\in\Z,
 \qquad |\mathcal Q|\equiv|\mathcal Q^C|\pmod p.
\end{equation}

\emph{Unique compensation.}
Choose $A\in\Omega$ with $RA\in\mathcal Q^C$. Every last-axis translation sends $A$
to another array in its $R$-orbit. Hence it can be compensated by
an earlier-axis translation. Freeness makes that translation unique,
defining a map $\phi_A:C\to R$ satisfying
\[
 \sigma_\beta A=\tau_{\phi_A(\beta)}A\qquad(\beta\in C).
\]
Commutativity and uniqueness give
$\phi_A(\beta+\gamma)=\phi_A(\beta)+\phi_A(\gamma)$ for
$\beta,\gamma\in C$; thus
$\phi_A$ is $\F_p$-linear. For $j\in[q]$, let $e_j$ be the
$j$th standard basis vector of $C$ and put
$\alpha^{(j)}=\phi_A(e_j)$. On an active block
$I=(i_1,\ldots,i_h,l)\in\mathcal J$, the equality above makes
$A^I$ invariant under translation by
\begin{equation}\label{eq:compensation-direction}
 (-\alpha^{(j)}_{1,i_1},\ldots,-\alpha^{(j)}_{h,i_h},
   \mathbf1_{j=l}).
\end{equation}
For $j\ne l$, the last component of this direction is zero.
Every earlier component must also be zero, since otherwise its
$p$ positive cells share a last coordinate, violating $b_l<p$.
For $j=l$, the last component is one. Every earlier component must
be nonzero, since a zero component would fix that earlier coordinate
along a positive $p$-orbit, violating $a_{i_s}<p$.

It follows that an earlier group $(s,i)$ cannot meet two last groups $l\ne l'$:
its compensation component for $e_l$ would be nonzero by the block
in group $l$ and zero by the block in group $l'$. Positivity of $a_i$
ensures that it meets at least one last group. Denote the unique
group by $f_s(i)$, defining $f_s:[k]\to[q]$ for each $s\in[h]$.
Put $\alpha_{s,i}=\alpha^{(f_s(i))}_{s,i}\in\F_p\setminus\{0\}$.
The compensation coordinates then satisfy
\begin{equation}\label{eq:compensation-form}
\alpha^{(j)}_{s,i}=
 \begin{cases}\alpha_{s,i},&j=f_s(i),\\
 0,&j\ne f_s(i).
 \end{cases}
 \qquad(s\in[h],\ i\in[k],\ j\in[q]).
\end{equation}

\emph{Profiles and an exact count.}
In an active block $I=(i_1,\ldots,i_h,j)\in\mathcal J$,
$f_s(i_s)=j$ for every $s\in[h]$.
The block is constant on the cosets of the one-dimensional subspace
spanned by
$(-\alpha_{1,i_1},\ldots,-\alpha_{h,i_h},1)$.
There are $p^h$ cosets, each containing $p$ cells. Every component
of the direction vector is nonzero, so along a coset each coordinate
takes every value in $\F_p$ once. Hence each coset meets a
single-coordinate hyperplane in exactly one cell. A \emph{profile}
assigns one coloured value to each coset. If the sum of their
numerical values is $t$, the block contributes $t$ to every slice
obtained by fixing one copy coordinate, while its total over all
cells is $pt$. For $t\in\NN$, the number of such profiles is
\begin{equation}\label{eq:block-profile}
 B_t=[z^t]\bigl(F(z)^{p^h}\bigr).
\end{equation}
Colours are attached once to a coset; invariance forces
the same colour on all its cells. In particular $B_0=1$.

Let $\mathcal B$ consist of block-weight arrays $(t_I)_{I\in\mathcal J}\in\NN^{\mathcal J}$
whose earlier one-coordinate margins are all $\mathbf a$, whose last
margin is $\mathbf b$, and which satisfy the following support
condition: for each $(s,i)\in[h]\times[k]$, all blocks
$I\in\mathcal J$ with $I_s=i$ and $t_I>0$ have the same last
index $I_{h+1}$. This index is $f_s(i)$; it exists because $a_i>0$.
Thus $(t_I)$ determines every $f_s$. Its support is
$\{I\in\mathcal J:t_I>0\}$, and every weight on the support is
less than $p$, since it is bounded by each incident margin.

Let $\widetilde\Omega=\{A\in\Omega:RA\in\mathcal Q^C\}$.
These arrays are in bijection with the following data: a block-weight
array $(t_I)\in\mathcal B$, a nonzero scalar $\alpha_{s,i}\in\F_p$
for each $(s,i)\in[h]\times[k]$, and a profile of weight $t_I$
on the cosets determined by these scalars in each block $I\in\mathcal J$.
In the reverse construction, \eqref{eq:compensation-form} compensates
every $\beta\in C$ and the coset property proves the margins.
In the forward construction, uniqueness of $\phi_A$ determines all
scalars and profiles. Thus the number of these arrays is
\[
 |\widetilde\Omega|=(p-1)^{hk}
       \sum_{(t_I)\in\mathcal B}
       \prod_{\substack{I\in\mathcal J\\t_I>0}}B_{t_I}.
\]
The set $\widetilde\Omega$ is a union of free $R$-orbits, precisely
those in $\mathcal Q^C$. Dividing by their common size $p^{hk}$ gives
\begin{equation}\label{eq:fixed-exact}
 |\mathcal Q^C|=
 \frac{(p-1)^{hk}}{p^{hk}}
 \sum_{(t_I)\in\mathcal B}
 \prod_{\substack{I\in\mathcal J\\t_I>0}}B_{t_I}.
\end{equation}

\emph{Integer division and support filtering.}
By Lemma~\ref{lem:binomial}, for $0<t<p$,
\begin{equation}\label{eq:block-divisibility}
 p^h\mid B_t,\qquad B_t/p^h\equiv\kappa_t/t\pmod p.
\end{equation}
On each earlier axis, all $k$ groups have positive margins, and a
block meets only one group on that axis. Hence every
$(t_I)\in\mathcal B$ has at least $k$ positive blocks. Each product
in \eqref{eq:fixed-exact} is therefore individually divisible by
$p^{hk}$; more than $k$ blocks leaves a factor $p$ after division.
With exactly $k$ blocks, each group on each earlier axis occurs once.
Its margin is then supplied by its unique block, so a block incident
with $i_1,\ldots,i_h$ has weight $a_{i_1}=\cdots=a_{i_h}$.
Distinctness forces
$i_1=\cdots=i_h$. Assigning these diagonal blocks to last groups is
therefore a whole-weight assignment: block $(i,\ldots,i,j)$
carries $a_i$, and the blocks assigned to $j$ have total $b_j$.
There are $T(\mathbf a,\mathbf b)$ such assignments. Therefore
\[
 |\mathcal Q^C|\equiv
 (p-1)^{hk}T(\mathbf a,\mathbf b)
 \prod_{i=1}^k(B_{a_i}/p^h)
 \equiv(-1)^{hk}T(\mathbf a,\mathbf b)
 \prod_{i=1}^k\frac{\kappa_{a_i}}{a_i}\pmod p.
\]
Combine with \eqref{eq:higher-quotient}.
\end{proof}

\begin{corollary}\label{cor:higher}
Let $d\ge2$ be fixed and let $F$ be an effective local rule. If there are fixed
integers $M\ge1$, $s\ge0$ with $\kappa_{Mt+s}\ne0$ for all $t\in\N$,
then $Z_F^{(d)}$ with unary one-coordinate margins is
$\shP$-complete. Hardness holds on positive-margin instances whose first
$d-1$ margin vectors coincide and whose last margin vector is constant.
\end{corollary}
\begin{proof}
For fixed $d$, the number of cells in a general input is
$\prod_{s=1}^d n_s\le(\sum_{s=1}^d n_s)^d$.
The coloured certificates of Lemma~\ref{lem:bounds}, with this cell
count in place of $mn$, therefore establish membership in $\shP$
and polynomial binary answer lengths for unary inputs.

For hardness, use the transformed weights $\mathbf a'$, target
$B'$, and count $T'=T(\mathbf a',B'\one_q)=q!\,U(\mathbf a,B)$
from the proof of Theorem~\ref{thm:criterion}. The weights
$a_i'$ are positive and pairwise distinct. For each prime $p$
chosen there, query $Z_{p,d}$ with $\mathbf a=\mathbf a'$ and
$\mathbf b=B'\one_q$. By Theorem~\ref{thm:higher}, dividing the
answer by $p^{hk}$ in the integers gives a known invertible
coefficient times $T'$ modulo $p$. Inverting it gives $T'\bmod p$.
The same CRT reconstruction recovers $T'$, and the integer quotient
$T'/q!$ recovers $U(\mathbf a,B)$.
Each query has positive margins, its first $h$ vectors are identical,
and its last vector is $B'\one_{qp}$. Its total is
$p\sum_{i=1}^k a_i'$ and its cell count is $(kp)^h(qp)$,
both polynomially bounded for fixed $d$. The queries depend only
on the source instance, so the reduction remains nonadaptive.
\end{proof}

Lemmas~\ref{lem:rational-effective} and \ref{lem:rational-period}
verify these hypotheses for every nonconstant rational local rule.

\end{document}